\documentclass[aps,prx,twocolumn,superscriptaddress,longbibliography,nofootinbib]{revtex4-2}

\usepackage{amsmath,amsthm,amssymb}
\usepackage{mathrsfs}
\usepackage{bm}
\usepackage{bbm}
\usepackage{dsfont}   
\usepackage{physics}
\usepackage{amsmath}
\usepackage{graphicx}
\usepackage{tikz}
\usetikzlibrary{arrows.meta}
\usetikzlibrary{arrows.meta,decorations.markings,decorations.pathmorphing,calc,fit}

\usepackage{graphicx}
\graphicspath{{images/}}
\usepackage{xcolor}
\usepackage{tikz}
\usepackage{tikz-cd}
\usetikzlibrary{decorations.pathreplacing}
\usepackage{framed}
\usepackage{enumitem}
\usepackage[normalem]{ulem}
\usepackage{comment}
\usepackage{booktabs}

\usepackage{algorithm}
\usepackage{algpseudocode}
\makeatletter\expandafter\def\csname ftype@algorithm\endcsname{32}\makeatother

\usepackage[colorlinks=true]{hyperref}

\definecolor{cblue}{RGB}{0,114,189}
\definecolor{cred}{RGB}{200,30,30}
\definecolor{cyellow}{RGB}{220,150,0}

\newcommand{\appref}[1]{\hyperref[#1]{App.~\ref*{#1}}}

\newcommand{\ident}{\mathds{1}}

\algrenewcommand\algorithmicrequire{\textbf{Input:}}
\algrenewcommand\algorithmicensure{\textbf{Output:}}

\newcommand{\msg}[2]{m_{#1 \to #2}}

\begin{document}

\title{Information-Optimal Correlated Decoding of Quantum LDPC Codes
}
\author{Zac Tobias}
\affiliation{Department of Physics, Stanford University, Stanford, California 94305}
\email{ztobias@stanford.edu}
\author{Benedikt Placke}
\affiliation{Rudolf Peierls Centre for Theoretical Physics, University of Oxford, Oxford OX1 3PU, United Kingdom}
\thanks{now at Google Quantum AI}
\email{placke@google.com}

\begin{abstract}

We introduce a variational framework for correlated decoding in quantum error correction and derive from it two general and efficient reweighting algorithms. Many practical decoders map the detector error model (DEM) of a noisy circuit onto a simpler DEM that is more efficient to decode, for example by decomposing hyperedges into the edges of a matching graph or by splitting the decoding problem of a CSS code into separate $X$ and $Z$ components. Such mappings discard correlations between error mechanisms, which correlated decoders aim to recover through syndrome-dependent reweighting. We formulate the goal of reweighting as minimising the Kullback--Leibler divergence between the distribution over errors induced by the original DEM and that of the simplified DEM, conditioned on the observed syndrome. For a fixed mapping, we show that the resulting information-optimal weights are those for which the simplified DEM reproduces the marginal probabilities of individual error mechanisms predicted by the original DEM. We derive two algorithms for approximating these optimal weights: one based on belief propagation, and one that uses error configurations returned by the decoder of the simplified DEM, generalising existing multi-pass decoding schemes. 
We demonstrate our framework across a range of codes and decoders. 
For the split $X/Z$ decoding problem of the gross code, our BP-based algorithm reduces the logical error rates of Tesseract and Relay-BP by factors of up to 16 and 20, respectively.
For the surface code, both algorithms outperform existing correlated matching schemes and BeliefMatching. For the colour code, our approach substantially improves Chromobius.
\end{abstract}

\maketitle

\section{Introduction and summary of results}

Fast and accurate decoding is essential for scalable fault-tolerant quantum computing~\cite{Dennis_2002,terhal2015quantum,google2025below_threshold}. At its core, decoding is a problem of statistical inference: given an error model and a syndrome extracted from stabiliser measurements, one seeks to determine an appropriate recovery operation. 
Since the decoding problem in full generality is computationally intractable~\cite{hsieh2011hardness,iyer2015hardness,Kuo2020hardnesses,walters2026color_code_decoding_hard}, there exists a natural tension between accuracy and computational efficiency when choosing an algorithm (the `decoder') for this task. The same is true for the noise model used as input for the decoder: a more faithful model of the noise is advantageous for performance, but in general makes the inference problem computationally more demanding~\cite{de2024decoding}.

This has motivated considerable research into mapping decoding problems onto simpler error models that can be decoded more efficiently. Examples include decomposing hyperedges into graph-like edges to enable minimum-weight perfect matching (MWPM)~\cite{fowler2013optimalcomplexitycorrectioncorrelated}, splitting CSS decoding problems into separate \(X\) and \(Z\) components~\cite{Delfosse_2014}, and projecting colour-code and bivariate bicycle decoding problems onto simpler matching graphs~\cite{PhysRevA.89.012317,sahay2026matchingdecoderbivariatebicycle}. These approaches share a common mathematical structure: the syndromes, error mechanisms, and their relation encoded in the original (source) model are mapped onto those of a simpler (target) model~\cite{tan2026generalizedmatchingdecoders2d,stock2026generalframeworkdecodingequivalences}. 

\begin{figure}[t]
    \centering
    \includegraphics[width=1.0\columnwidth]{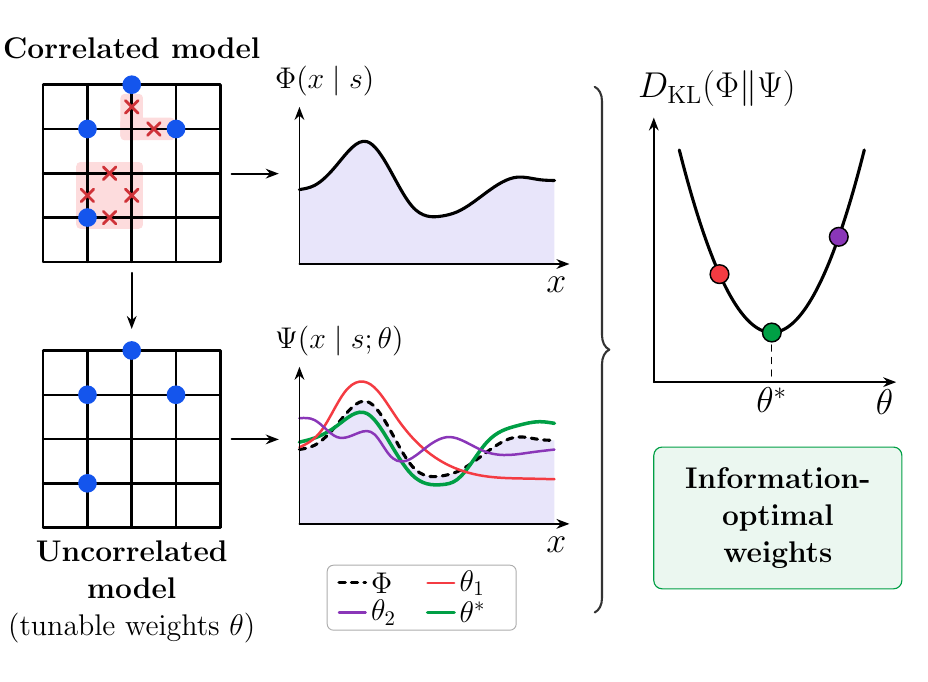}
   \caption{%
Information-optimal weights: A correlated error model (top left), usually obtained from decomposing a larger DEM, is mapped onto a simpler, uncorrelated error model with tunable weights $\theta$ (bottom left). Different weights give different distributions over errors $\Psi(x\mid s;\theta)$, approximating the correlated distribution $\Phi(x\mid s)$ to varying degrees. The KL divergence $D_{\mathrm{KL}}(\Phi\,\|\,\Psi)$ quantifies how close the two distributions are, and the information-optimal weights $\theta^*$ are those that minimise it. For a fixed decomposition, we derive a simple condition characterising $\theta^*$ and use it to develop two efficient algorithms for approximating these weights.
}
    \label{fig:intro}
\end{figure}

When mapping a decoding problem onto a simpler one, a single source error mechanism may be mapped onto several target error mechanisms, inducing correlations between them. 
However, the most common framework for formulating decoding problems, in terms of a detector error model (DEM), assumes that all error mechanisms occur independently. When mapping between DEMs, onc hence needs to also specify how to assign individual probabilities to the target error mechanisms. If this is done too naively, the simplified error model may assign probabilities to error configurations that differ substantially from those induced by the original model, potentially compromising decoding accuracy. Correlated decoding seeks to account for these neglected correlations by adjusting the probabilities, or equivalently the weights, of the target error mechanisms.
This reweighting is typically done for each individual syndrome instance. This improves performance by guiding the reweighting to preserve correlations most relevant to the particular instance.

Existing correlated decoding schemes differ in how they obtain and incorporate information about these correlations. For example, multi-pass correlated matching schemes use the error configurations returned by one matching pass to inform the weights used in subsequent passes~\cite{fowler2013optimalcomplexitycorrectioncorrelated,Paler_2023,PhysRevA.108.022401,shutty2024efficientnearoptimaldecodingsurface}, while BeliefMatching~\cite{Higgott_2023} uses belief propagation on the original error model to determine the weights of a matching graph. These approaches focus on how information from the original decoding problem can be incorporated into the simplified model. Here, we take a complementary perspective and ask what statistical properties the simplified model should reproduce. In particular, given a (fixed) mapping between two decoding problems, what is the \emph{optimal} choice of weights for the target error mechanisms?

To address this question, we first introduce a mathematical formalism for mapping between decoding problems (\autoref{sec:mapping}). We then use this formalism to develop a general variational framework for correlated decoding (\autoref{sec:inf_opt_weights}). For a given syndrome, our aim is to choose the weights of the target model so that it assigns probabilities to error configurations that are as close as possible to those predicted by the source model. We quantify the discrepancy between the two distributions using the Kullback--Leibler (KL) divergence. This measures their statistical distinguishability and can be interpreted in terms of the information lost when approximating one distribution by another.
We thus view correlated decoding as a variational problem, minimising the KL divergence over the weights of the target error mechanisms. We refer to the resulting weights as \emph{information-optimal}; this optimality is relative to the chosen mapping, which we take as given (see \autoref{fig:intro}). Related variational principles have been used in classical coding theory to study iterative decoding of turbo and LDPC codes~\cite{817505,1302292}. They also form the basis of expectation propagation, a general method for approximate statistical inference~\cite{minka2013expectationpropagationapproximatebayesian}.

\begin{figure*}[t]
    \centering
    \resizebox{0.8\textwidth}{!}{
\usetikzlibrary{arrows.meta,decorations.markings,decorations.pathmorphing,calc,fit}%
\begin{tikzpicture}[
 font=\footnotesize, >=Latex,
 arr/.style={-{Latex[length=2mm]}, semithick, black!65},
 panel/.style={draw=#1,fill=#1!5,rounded corners=2pt},
 heading/.style={font=\footnotesize\bfseries,align=center},
 box/.style={panel=#1,text width=3.45cm,align=center,inner sep=4pt},
 zoom/.style={dashed,black!45,thin}
]
\definecolor{src}{RGB}{65,105,155}
\definecolor{tgt}{RGB}{180,120,45}
\definecolor{orig}{RGB}{170,60,60}
\definecolor{meth}{RGB}{55,120,95}
\node[heading] at (0,3.55) {Mapping between DEMs};
\node[heading] at (4.9,3.55) {Variational framework};
\node[heading] at (10.0,3.55) {Reweighting algorithms};
\node[panel=orig,minimum width=3.6cm,minimum height=1.6cm] (S) at (0,2.4) {};
\node[heading] at (0,2.98) {Original DEM};
\node at (0,2.68) {$(H,p,L)$};
\draw[orig,fill=orig!15,rounded corners=4pt] (-1.0,1.75) rectangle (1.0,2.45);
\foreach \x in {-.82,.82} \foreach \y in {1.88,2.32} \fill[orig] (\x,\y) circle (2pt);
\node[orig] at (0,2.1) {$p$};
\node[draw=black!60,fill=black!3,rounded corners=2pt,minimum width=3.6cm,minimum height=4.15cm] (BIG) at (0,-1.025) {};
\draw[arr] (S.south)--(BIG.north) node[midway,right,font=\footnotesize]{$f_\bullet$};
\node[draw=src,dashed,fill=src!6,rounded corners=2pt,minimum width=3.3cm,minimum height=1.6cm] (IM) at (0,0.15) {};
\node[heading] at (0,0.75) {Induced model};
\node at (0,0.39) {$(\widetilde H,\widetilde L),\,\Phi$};
\foreach \x in {-.85,.85}{\draw[src,thick] (\x,-.53)--(\x,.11); \foreach \y in {-.53,.11} \fill[src] (\x,\y) circle (2pt);}
\draw[src,thick,decorate,decoration={zigzag,amplitude=1.6pt,segment length=4pt}] (-.85,-.21)--(.85,-.21);
\node[font=\fontsize{6.2}{7}\selectfont,text=src,inner sep=0pt] at (0,.005) {Correlated};
\draw[arr] (0,-0.70)--(0,-1.55);
\node[font=\scriptsize,text=red!55!black,align=right,anchor=east] at (-0.08,-1.125) {Discard\\correlations};
\node[font=\scriptsize,text=meth,align=left,anchor=west] at (0.08,-1.125) {Choose\\weights $\psi$};
\node[draw=tgt,dashed,fill=tgt!6,rounded corners=2pt,minimum width=3.3cm,minimum height=1.42cm] (TD) at (0,-2.29) {};
\node[heading] at (0,-1.80) {Target DEM};
\node at (0,-2.14) {$(\widetilde H,\psi,\widetilde L)$};
\foreach \x/\l/\a in {-.85/e/west,.85/{e'}/east}{\draw[tgt,thick] (\x,-2.86)--(\x,-2.42); \foreach \y in {-2.86,-2.42} \fill[tgt] (\x,\y) circle (2pt);}
\node[tgt,anchor=east] at (-.9,-2.64) {$\psi_e$};
\node[tgt,anchor=west] at (.9,-2.64) {$\psi_{e'}$};
\node[box=src,minimum height=.95cm] (P) at (4.9,2.4) {\textbf{Induced posterior}\\[2pt] $\Phi(x\vert\tilde s)$};
\node[box=meth,minimum height=1.35cm] (K) at (4.9,0.15) {\textbf{Information-optimal}\\\textbf{reweighting}\\[3pt] $\displaystyle\psi^*=\operatorname*{arg\,min}_{\psi}D_{\mathrm{KL}}(\Phi\Vert\Psi)$};
\node[box=tgt,minimum height=.95cm] (Q) at (4.9,-2.15) {\textbf{Target posterior}\\[2pt] $\Psi(x\vert\tilde s;\psi)$};
\draw[arr] (P.south)--(K.north);
\draw[arr] (Q.north)--(K.south);
\node[panel=meth,minimum width=4.05cm,minimum height=2.448cm] (BP) at (10.0,1.42) {};
\node[heading,text width=3.8cm] at (10.0,2.27) {Extrinsic BP\\reweighting};
\begin{scope}[shift={(10.0,1.12)},yscale=1.10]
\foreach \i/\x in {1/-1,2/0,3/1}{
 \node[circle,fill=src,inner sep=2.2pt] (z\i) at (\x,.51) {};
 \node[rectangle,fill=meth,inner sep=2.2pt] (g\i) at (\x,.14) {};
 \node[circle,fill=tgt,inner sep=2.2pt] (x\i) at (\x,-.36) {};
 \draw[black!50] (z\i)--(g\i);
 \draw[meth,thick,postaction={decorate},decoration={markings,mark=at position .95 with {\arrow{Latex[length=1.7mm]}}}] (g\i)--(x\i);
}
\draw[black!50] (z1)--(g2) (z3)--(g2);
\foreach \i/\x in {1/-1.5,2/-.5,3/.5,4/1.5}
 \node[rectangle,fill=black!65,inner sep=1.8pt] (c\i) at (\x,-.58) {};
\foreach \i/\j in {1/2,2/3,3/4} \draw[black!50] (x\i)--(c\i) (x\i)--(c\j);
\end{scope}
\node[panel=meth,minimum width=4.05cm,minimum height=2.448cm] (CR) at (10.0,-1.42) {};
\node[heading,text width=3.8cm] at (10.0,-.57) {Generalised correlated\\reweighting};
\node[align=center,font=\footnotesize] (dec) at (9.05,-1.78) {Error\\configurations};
\node[align=center,font=\footnotesize] (rew) at (10.95,-1.78) {Updated\\weights};
\draw[arr,meth] (dec.north) -- ++(0,.32) -| (rew.north);
\draw[arr,meth] (rew.south) -- ++(0,-.30) -| (dec.south);
\coordinate (branch) at ($(K.east)!.55!(K.east-|BP.west)$);
\draw[semithick,black!65] (K.east)--(branch);
\node[black!65,font=\normalsize] at ($(K.east)!.5!(branch)+(0,.18)$) {$\approx$};
\draw[arr] (branch)|-(BP.west);
\draw[arr] (branch)|-(CR.west);
\node[fit=(P)(K)(Q)(BP)(CR),inner xsep=8pt,inner ysep=7pt] (Z) {};
\draw[black!40,dashed,rounded corners=3pt] (Z.north west)--(Z.north east)--(Z.south east)--(Z.south west);
\draw[zoom] (BIG.north east)--(Z.north west);
\draw[zoom] (BIG.south east)--(Z.south west);
\node[font=\footnotesize,black!65] at (0,-3.45) {\autoref{sec:mapping}};
\node[font=\footnotesize,black!65] at (4.9,-3.45) {\autoref{sec:inf_opt_weights}};
\node[font=\footnotesize,black!65] at (10.0,-3.45) {\autoref{sec:bp} and~\ref{sec:correlated-matching}};
\end{tikzpicture}}
    \caption{%
    Overview of the paper. \textbf{Left:} a chain map $f_\bullet$ maps the original DEM onto the target complex, giving an induced model with correlated error mechanisms. Discarding these correlations and choosing weights $\psi$ gives the target DEM (\autoref{sec:mapping}). \textbf{Centre:} conditioning on the observed syndrome $\tilde s$ gives the induced posterior $\Phi(x\mid\tilde s)$ and the target posterior $\Psi(x\mid\tilde s;\psi)$. The information-optimal weights $\psi^*$ minimise the KL divergence between them (\autoref{sec:inf_opt_weights}). \textbf{Right:} two algorithms approximate $\psi^*$: extrinsic BP reweighting, which runs belief propagation on the mapping Tanner graph (\autoref{sec:bp}), and generalised correlated reweighting, which iteratively updates the weights using error configurations returned by the target decoder (\autoref{sec:correlated-matching}).}
    \label{fig:overview}
\end{figure*}
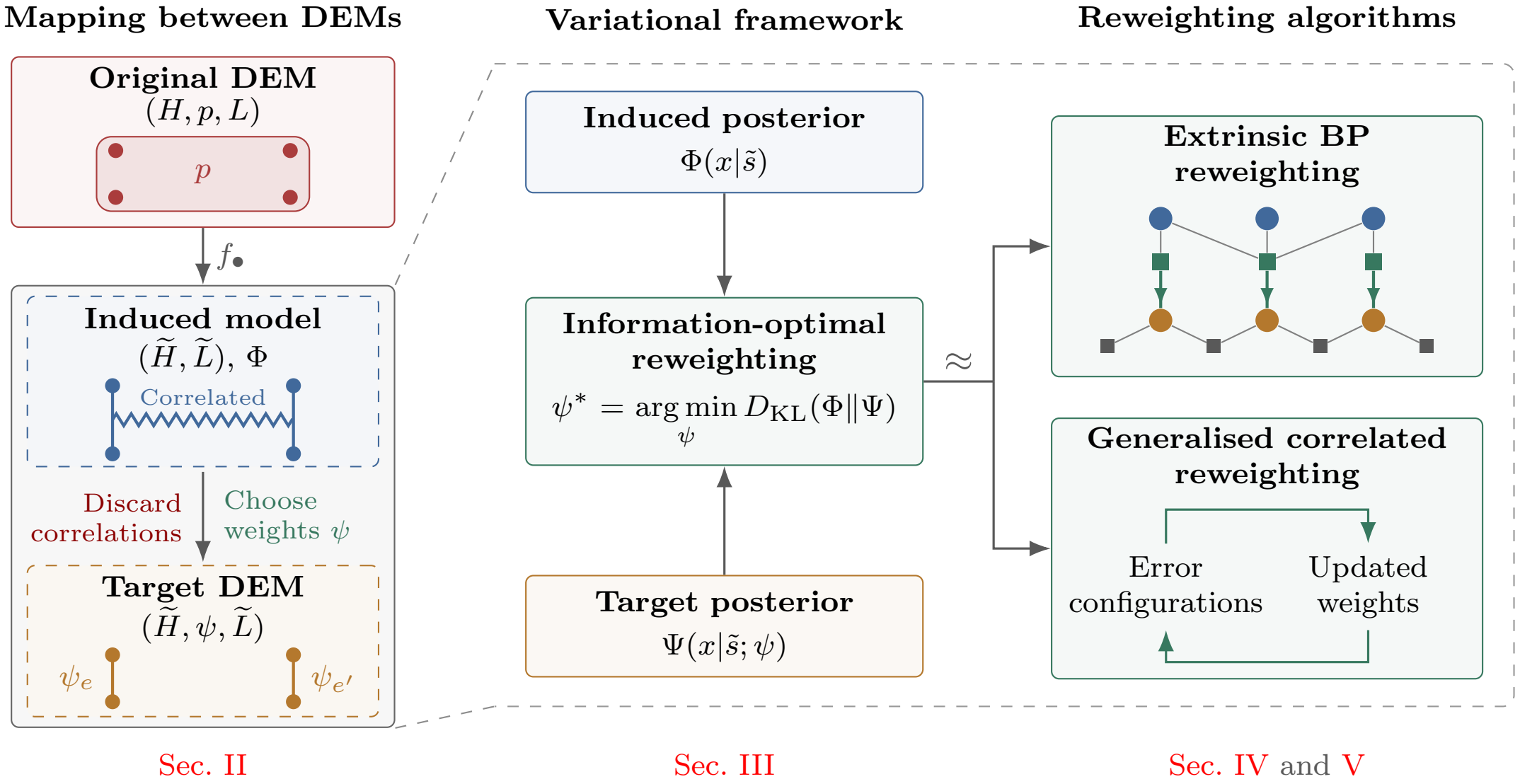

We show that the information-optimal weights satisfy a remarkably simple condition: given the observed syndrome, the probabilities of individual target error mechanisms occurring (marginals) must match those predicted by the source model. This condition, which amounts to matching the first moments of the two distributions, holds irrespective of the particular mapping or decoding algorithm employed, and we refer to it as the `moment-matching condition'. We further show that the information-optimal weights carry only the information about each error mechanism that the target decoder cannot obtain on its own. This notion of `extrinsic information' is central to iterative decoding in classical coding theory~\cite{485714,661103}. Despite its simple form, solving the moment-matching condition exactly is generally intractable, as it requires evaluating the marginals of both the source and target models conditioned on the observed syndrome. We therefore derive two complementary methods for approximating the information-optimal weights, both of which are applicable to arbitrary mappings between error models. An overview of the framework and the resulting algorithms is shown in \autoref{fig:overview}.

Our first method uses belief propagation (BP) to approximate the information-optimal weights (\autoref{sec:bp}). We derive a reweighting algorithm that satisfies the moment-matching condition at the level of BP: at a fixed point, the BP estimates of the marginals under the source and target models agree. This is achieved by constructing a Tanner graph that incorporates both decoding problems and the mapping between them, which we call the \emph{mapping Tanner graph}. The resulting BP messages provide estimates of the information-optimal weights. We call this preprocessing scheme extrinsic belief propagation (EBP). 
EBP differs from earlier reweighting schemes: while e.g. BeliefMatching~\cite{Higgott_2023} uses BP estimates of the marginals to reweight the target model, EBP changes the reweighting rule to incorporate only the extrinsic information of the problem.
Related augmented Tanner graph constructions have been used to eliminate short cycles in the source Tanner graph, as in the GARI method~\cite{Maan_2026}. However, whereas GARI uses the resulting graph for decoding itself, we use BP on the mapping Tanner graph only as a preprocessing step, leaving the choice of target decoder unrestricted.

Our second method uses the target decoder itself to approximate the information-optimal weights, yielding a generalised correlated multi-pass decoding scheme and, in particular, a generalised `correlated matching' scheme (\autoref{sec:correlated-matching}). Starting from the moment-matching condition, we derive a procedure for reweighting the target model using information extracted from error configurations returned by the target decoder. This extends the underlying idea of existing multi-pass correlated matching schemes~\cite{fowler2013optimalcomplexitycorrectioncorrelated,Paler_2023} to arbitrary mappings between error models and to any target decoder providing representative error configurations. Beyond this generalisation, our framework exposes a limitation of conventional correlated matching schemes: they exploit information about the presence of error mechanisms while neglecting the information contained in their absence. The moment-matching condition provides a principled way to incorporate this missing information, yielding a reweighting scheme that consistently outperforms conventional two-pass MWPM.

We demonstrate the utility of our framework and the two algorithms derived from it across a range of codes, mappings between error models, and decoding algorithms (Secs.~\ref{sec:BP-numerics} and \ref{sec:cm-numerics}). For the surface code, both EBP and generalised correlated matching improve upon existing correlated matching schemes, with EBP also outperforming BeliefMatching and reducing the logical error rate relative to correlated MWPM by up to a factor of two (\autoref{fig:sc_BP_data}). For the colour code, EBP improves the performance of Chromobius by a factor of up to four at distance 13 (\autoref{fig:chromobius_BP_data}). For the gross code, EBP reduces the logical error rates of Relay-BP and Tesseract~\cite{beni2025tesseract} when decoding separate $X/Z$ components of the source DEM by up to an order of magnitude, with EBP-Relay-BP outperforming bare Relay-BP decoding of the full error model at substantially lower cost (\autoref{fig:gross_BP_data}). These results demonstrate that substantial improvements to performance are possible by modifying the reweighting rules, without modifying the underlying target decoding algorithms.

More broadly, our framework provides a systematic approach to the design of correlated decoders. By separating the question of what information the target model should reproduce from the question of how to compute the corresponding weights, we establish a common theoretical basis for understanding existing correlated decoding schemes and deriving new ones.

\tableofcontents

\section{Mapping between DEMs}
\label{sec:mapping}

A detector error model (DEM) abstracts the noise in a quantum circuit with detectors and logical observables, such as a memory circuit of a quantum error-correcting code, into $n$ independent fault mechanisms~\cite{gidney2021stim}. The DEM serves as the input to a decoder, whose task is to infer which logical observables have been flipped given the observed detector outcomes.

Formally, a DEM is specified by a triple $(H,p,L)$. An error realisation is a vector $z\in\mathbb{F}_2^n$, with $z_h=1$ if mechanism $h$ occurs and $z_h=0$ otherwise. The binary matrices $H\in\mathbb{F}_2^{m\times n}$ and $L\in\mathbb{F}_2^{k\times n}$ record the effect of $z$ on the $m$ detectors and the $k$ logical observables of the decoding problem,
\begin{equation}\label{eq:dem_intro}
  s=Hz\in\mathbb{F}_2^m,\qquad \gamma=Lz\in\mathbb{F}_2^k,
\end{equation}
where $H_{ih}=1$ if mechanism $h$ flips detector $i$, and $L_{ih}=1$ if mechanism $h$ flips logical observable $i$.
The vector $p=(p_1,\dots,p_n)$ gives the probability $p_h$ with which each mechanism occurs, so that a given error realisation $z$ occurs with probability
\begin{equation}\label{eq:product_measure}
  P(z)=\prod_h p_h^{z_h}(1-p_h)^{1-z_h}.
\end{equation}
In this way, a DEM defines a weighted hypergraph, where mechanism $h$ flips the set of detectors given by column $h$ of $H$.

Given an observed detector outcome $s$, which we refer to as the syndrome, the task of decoding is to infer the logical outcome $\gamma\in\mathbb{F}_2^k$ of the error that caused it. The optimal decoding strategy is to return the most probable logical class given the syndrome,
\begin{equation}
  \hat\gamma_{\mathrm{opt}}(s)=\arg\max_\gamma P(\gamma\mid s),
  \label{eq:optimal-decoding}
\end{equation}
where
\begin{equation}
  P(\gamma\mid s)\propto\sum_{z:\,Hz=s,\;Lz=\gamma}P(z),
\end{equation}
but this in general requires a sum over exponentially many errors and is intractable \cite{iyer2015hardness}.
A common simplification of the problem is most-likely-error (MLE) decoding, which neglects the degeneracy of errors within each logical class. Instead, it finds the single most probable error consistent with $s$ and identifies the logical class it belongs to,
\begin{equation}
  \hat\gamma(s)=L\,\hat z(s),\qquad
  \hat z(s)=\arg\max_{z\in\mathbb{F}_2^n:\;Hz=s}P(z).
\end{equation}
Finding $\hat z$ is still computationally intractable for general DEMs, since it corresponds to solving a minimum-weight matching problem on a hypergraph \cite{hsieh2011hardness,Kuo2020hardnesses,walters2026color_code_decoding_hard}.
However, this simplified problem is tractable in special cases of interest.
In particular, for \emph{matchable} DEMs, where each mechanism flips at most two detectors, the hypergraph reduces to a graph, and $\hat z$ can be found efficiently using the blossom algorithm~\cite{Edmonds1965blossom,Higgott_2025}. This is called minimum-weight perfect matching (MWPM).
More generally, search-based heuristics have been shown to lead to good performance in practice when applied to the MLE problem \cite{beni2025tesseract}.

As a result, a common decoding strategy for certain code families is to map a hypergraph DEM onto a graph-like one, which can then be decoded by MWPM. The standard example of this is the surface code under circuit-level noise~\cite{higgott2021pymatchingpythonpackagedecoding,fowler2013optimalcomplexitycorrectioncorrelated} but has also been explored for translation-invariant codes more generally \cite{sahay2026matchingdecoderbivariatebicycle,tan2026generalizedmatchingdecoders2d}.

This is an instance of a more general strategy, in which the original DEM, which we call the source DEM, is mapped onto a second DEM, the target DEM, which can be decoded more efficiently. The observed syndrome is then decoded on the target DEM. Beyond matching, the target DEM can itself be a hypergraph. For CSS codes under circuit-level noise, for example, a common choice is to split the decoding problem into separate $X$ and $Z$ components, each of which is smaller and can be decoded independently by hypergraph decoders such as Tesseract \cite{beni2025tesseract} or Relay-BP \cite{müller2025improvedbeliefpropagationsufficient}.

We now set out the mapping between source and target DEMs in detail, first considering the detector and logical structure and then the noise model.

\subsection{Mapping error mechanisms, detectors and logicals}\label{sec:DEM_map_chain_map}

We first consider how the error mechanisms, detectors and logical observables of the source DEM map onto those of the target DEM. We refer to the error mechanisms of the source and target DEMs as source and target mechanisms, respectively. An operator $A\in\mathbb{F}_2^{\tilde n\times n}$ maps each source mechanism to a set of target mechanisms, such that a source error configuration $z$ maps onto a target error configuration $x=Az\in \mathbb{F}_2^{\tilde n}$. Similarly, an operator $B\in\mathbb{F}_2^{\tilde m\times m}$ maps the detectors of the source DEM to the detectors of the target DEM, such that a source syndrome $s$ maps onto a target syndrome $\tilde{s}=Bs\in \mathbb{F}_2^{\tilde m}$.

For the map $(A,B)$ to be useful for decoding, the target mechanisms onto which a source mechanism is mapped must together flip exactly the target detectors onto which its source detectors are mapped. Equivalently, the mapped error $Az$ must have the mapped syndrome $BHz$ for every error $z$, that is,
\begin{equation}\label{eq:detector-map}
    \tilde HA=BH,
\end{equation}
where $\tilde H$ is the parity check matrix of the target DEM. Similarly, we would like the target mechanisms onto which a source mechanism is mapped to collectively flip the same logical observables as the source mechanism. This amounts to equipping the target DEM with a logical matrix $\tilde L\in\mathbb{F}_2^{k\times\tilde n}$ satisfying
\begin{equation}
    \tilde LA=L.
    \label{eq:logical-map}
\end{equation}
Such a logical matrix exists if and only if $\ker A\subseteq\ker L$, that is, if source error configurations with the same image under $A$ flip the same logical observables.

The mapping of the detector and logical structure of a DEM can be formulated in terms of chain complexes. We associate the source DEM with a chain complex $\mathcal C_\bullet$, consisting of the vector spaces $\mathcal C_1=\mathbb{F}_2^n$ and $\mathcal C_0=\mathbb{F}_2^m\oplus\mathbb{F}_2^k$, with boundary operator\begin{equation}
    \partial=\begin{pmatrix}H\\L\end{pmatrix}.
\end{equation}
The boundary operator thus maps an error configuration $z\in C_1$ onto its syndrome and logical outcome $s\oplus\gamma\in C_0$. The target DEM is described in the same way by a second chain complex $\tilde C_\bullet$, with $\tilde C_1=\mathbb{F}_2^{\tilde n}$, $\tilde C_0=\mathbb{F}_2^{\tilde m}\oplus\mathbb{F}_2^k$ and boundary operator $\tilde\partial=(\tilde H;\tilde L)$.

The conditions in \autoref{eq:detector-map} and \autoref{eq:logical-map} together define a chain map $f:\mathcal C_\bullet\to\tilde{\mathcal C}_\bullet$, with components $f_1=A$ and $f_0=B\oplus I_k$ satisfying $\tilde\partial f_1=f_0\partial$. Equivalently, the following diagram commutes
\begin{equation}
\begin{tikzcd}
    \mathcal C_1 \arrow[r,"\partial"] \arrow[d,"f_1"'] &
    \mathcal C_0 \arrow[d,"f_0"]\\
    \tilde{\mathcal C}_1 \arrow[r,"\tilde\partial"'] &
    \tilde{\mathcal C}_0
\end{tikzcd}.
\label{eq:chain-map}
\end{equation}

At the level of decoding, the chain map allows us to infer the logical outcome of the source DEM by decoding the mapped syndrome $\tilde{s}=Bs$ on the target DEM. The target decoder either returns a logical outcome $\hat\gamma$ directly or an error configuration $\hat x$, from which we obtain $\hat\gamma=\tilde L\hat x$\footnote{Alternatively, the logical outcome can be inferred by lifting the target error configuration $\hat x$ onto a source error configuration $\ell(\hat x)$ satisfying $H\ell(\hat x)=s$, and returning $\hat\gamma=L\ell(\hat x)$. This is the approach taken by Chromobius~\cite{gidney2023newcircuitsopensource}.}.

\subsection{Mapping the noise model}\label{sec:noise_map}

It remains to map the noise model of the source DEM. 
The probabilities $p$ of the independent source mechanisms define a product measure $P(z)$ on $\mathcal C_1$. This induces a measure on $\tilde{\mathcal C}_1$ via the map $A$ 
\begin{equation}
    \Phi(x) \equiv A_* P(x) = \sum_{z:\,Az=x}P(z).
    \label{eq:phi_def}
\end{equation}
where $A_*P$ denotes the pushforward of $P$ by $A$.
Conditioning on the mapped syndrome $\tilde{s}=Bs$ gives the \emph{induced posterior},
\begin{equation}
    \Phi(x\mid \tilde{s})\propto\Phi(x)\,\ident[\tilde Hx=\tilde{s}].
    \label{eq:induced-posterior}
\end{equation}
Equivalently, $\Phi(x\mid \tilde s) = A_* P(x \mid BH z = \tilde s)$ is the pushforward of the source posterior. If $B$ is injective, the detector consistency condition $\tilde HA=BH$ ensures that
\begin{equation}
    Hz=s\iff BHz=Bs\iff\tilde Hx=\tilde{s},
\end{equation}
for $x=Az$. Hence, conditioning on the mapped syndrome is equivalent to conditioning on the source syndrome. Remarkably, in this case, although information about the source error configuration may be lost when $A$ is not injective, the chain map condition ensures that the induced posterior preserves the logical probabilities of the source posterior exactly,
\begin{equation}
    \Phi_L(\gamma\mid \tilde{s})=P(\gamma\mid s),
    \label{eq:logical-preservation}
\end{equation}
where $\Phi_L(\cdot\mid \tilde{s})$ denotes the distribution over logical configurations $\gamma=\tilde Lx$ under the induced posterior. Thus, if the syndrome map $B$ is injective, then optimal logical decoding under the full induced posterior is equivalent to optimal logical decoding on the source DEM. This is true even if the error map $A$ is not injective: since $\ker A \subseteq \ker L$ by assumption and for a valid chain map $\ker A \subseteq \ker(BH)$, $A$ can only merge error configurations that have the same mapped syndrome and the same logical outcome.

Since a single source mechanism can be mapped onto several target mechanisms, the map $A$ can introduce correlations between the target mechanisms. The induced prior $\Phi$ is therefore not, in general, a product measure and does not itself define a valid noise model for the target DEM. We instead assign each target mechanism $e$ a probability $\psi_e(1)=1-\psi_e(0)$, defining a product measure on $\tilde{\mathcal C}_1$, which we refer to as the \emph{target prior},
\begin{equation}
    \Psi(x)=\prod_e\psi_e(1)^{x_e}\,\psi_e(0)^{1-x_e}
    =\prod_e\psi_e(x_e).
    \label{eq:psi_prior}
\end{equation}
Conditioning on the mapped syndrome $\tilde{s}=Bs$ gives the \emph{target posterior},
\begin{equation}
    \Psi(x\mid \tilde{s})\propto\Psi(x)\,\ident[\tilde Hx=\tilde{s}].
    \label{eq:target-posterior}
\end{equation}

Combining the chain map introduced in \autoref{sec:DEM_map_chain_map} with a choice of these probabilities defines what we refer to as a \emph{DEM map},
\begin{equation}
    (H,p,L)\longmapsto(\tilde H,\psi,\tilde L),
    \label{eq:dem-map}
\end{equation}
where $\psi=(\psi_1,\dots,\psi_{\tilde n})$, with $\psi_e\equiv\psi_e(1)$, specifies the probabilities of the target mechanisms. In slight abuse of nomenclature, we refer to $\psi$ as the weights of the target DEM, since these determine the (hyper)edge weights $w_e=\log\frac{\psi_e(0)}{\psi_e(1)}$ used by the target decoder.

Whilst the induced distribution $\Phi$ is fixed by the source noise model and the chain map, we are free to choose the weights defining $\Psi$. Since the induced posterior $\Phi(\cdot\mid \tilde{s})$ reproduces the logical probabilities of the source posterior when $B$ is injective, we seek to choose these weights such that the target posterior $\Psi(\cdot\mid \tilde{s})$ is as close as possible to the induced posterior. As we are approximating the posterior rather than the prior, the weights may depend on the observed syndrome. How these weights should be chosen is the subject of \autoref{sec:inf_opt_weights}.

\section{Information-optimal weights}\label{sec:inf_opt_weights}

Mapping onto a target DEM disregards the correlations between target mechanisms induced by the chain map. If a source mechanism is mapped onto two target mechanisms $e$ and $f$, for example, then $x_e$ and $x_f$ are correlated under $\Phi$, whereas they are independent under any target prior $\Psi$. The usual choice of weights, $\psi_e(x_e)=\Phi(x_e)$, reproduces the marginal of each target mechanism, but is fixed, independent of the syndrome.

When decoding, however, we condition on the syndrome, and the effect of these correlations can then become significant. If the syndrome suggests that $x_e$ has been flipped, then the source mechanism shared with $f$ is more likely to have occurred, and so $x_f$ is also more likely to have been flipped. Fixed weights cannot capture this, since in the target posterior $\Psi(x\mid \tilde{s})$ the target mechanisms interact only through the constraint $\tilde{H}x=\tilde{s}$. By instead allowing the weights to depend on $\tilde{s}$, the target DEM can absorb some of these nontrivial correlations, so that $\Psi(x\mid \tilde{s})$ more closely approximates the induced posterior $\Phi(x\mid \tilde{s})$ of \autoref{eq:induced-posterior}.

We quantify how closely $\Psi(x\mid \tilde{s})$ approximates $\Phi(x\mid \tilde{s})$ by the Kullback--Leibler (KL) divergence, and choose the weights to minimise it. This is a variational problem, whose solution we call the information-optimal weights. We show that these are the weights for which the target posterior reproduces the marginals of the induced posterior, $\Psi(x_e\mid \tilde{s})=\Phi(x_e\mid \tilde{s})$ for all $e$.

\subsection{Measuring the cost of a DEM map}\label{sec:map_cost}

The target decoder only has access to the target DEM, and hence to the target posterior $\Psi(\cdot\mid\tilde{s})$. In general, this posterior cannot capture all of the correlations present in the induced posterior $\Phi(\cdot\mid\tilde{s})$. Our aim is to choose the weights of the target DEM so as to minimise the information loss incurred by this approximation. A standard measure of this information loss is the Kullback--Leibler (KL) divergence~\cite{Cover2006}. We therefore define the cost of a DEM map for a given syndrome as
\begin{equation}
    D_{\mathrm{KL}}(\Phi\|\Psi)=\sum_x\Phi(x\mid\tilde{s})\log\frac{\Phi(x\mid\tilde{s})}{\Psi(x\mid\tilde{s})},
    \label{eq:kl-def}
\end{equation}
which is non-negative and vanishes if and only if the induced and target posteriors coincide.

In the following, we relate this measure of information loss directly to the loss in decoding performance, assuming an optimal decoder.
Let $\Phi_L(\cdot\mid \tilde{s})$ and $\Psi_L(\cdot\mid \tilde{s})$ denote the distributions over logical configurations $\gamma=\tilde Lx$ under the induced and target posteriors, respectively. In the following, we assume that the syndrome map $B$ is injective and hence the induced posterior preserves the logical distribution of the source DEM exactly (see \autoref{sec:noise_map}), i.e., $\Phi_L(\gamma\mid \tilde{s}=Bs)=P(\gamma\mid s)$ for all $\gamma\in\mathbb{F}_2^k$. Under this condition, the data-processing inequality gives
\begin{equation}
    D_{\mathrm{KL}}(P_L\|\Psi_L)=D_{\mathrm{KL}}(\Phi_L\|\Psi_L)
    \leq D_{\mathrm{KL}}(\Phi\|\Psi),
\end{equation}
where $P_L(\cdot\mid s)=P(\gamma=\cdot\mid s)$ and we suppress the conditioning on $s$ and $\tilde{s}$ for notational convenience. Thus, the cost of the DEM map bounds the KL divergence between the logical distributions of the source and target DEMs.

By Pinsker's inequality, we can further bound the total-variation distance between these logical distributions,
\begin{equation}
\begin{split}
    \mathrm{TV}(P_L,\Psi_L)
    &\equiv\frac{1}{2}\sum_\gamma|P_L(\gamma)-\Psi_L(\gamma)|\\
    &\leq\sqrt{\frac{1}{2}D_{\mathrm{KL}}(P_L\|\Psi_L)}\\
    &\leq\sqrt{\frac{1}{2}D_{\mathrm{KL}}(\Phi\|\Psi)}
    \equiv\delta(\tilde{s}).
\end{split}
\label{eq:logical-tv-bound}
\end{equation}

Let $\gamma^\ast$ and $\hat\gamma$ denote the most likely logical classes under the source and target posteriors, respectively. If the margin between the two most likely logical classes under the source posterior satisfies
\begin{equation}
\begin{split}
    \Delta(s)&=P(\gamma^\ast\mid s)
    -\max_{\gamma\neq\gamma^\ast}P(\gamma\mid s)
    >2\delta(\tilde{s}),
\end{split}
\end{equation}
then it is guaranteed that  $\hat\gamma=\gamma^\ast$, i.e. the optimal decoding on the target DEM reproduces the optimal decoding decision of the source DEM.

More generally, we can bound the increase in the logical error rate even when the two decoding decisions differ. The respective failure probabilities of optimal decoding on the source and target DEMs are $P_{\rm fail}^{\rm opt}(s)=1-P(\gamma^\ast\mid s)$ and $P_{\rm fail}^{\Psi}(s)=1-P(\hat\gamma\mid s)$. Since $\hat\gamma$ maximises $\Psi_L$, we have
\begin{equation}
\begin{split}
    P_{\rm fail}^{\Psi}(s)-P_{\rm fail}^{\rm opt}(s)
    &=P_L(\gamma^\ast)-P_L(\hat\gamma)\\
    &\leq P_L(\gamma^\ast)-\Psi_L(\gamma^\ast)\\
    &\quad+\Psi_L(\hat\gamma)-P_L(\hat\gamma)\\
    &\leq 2\,\mathrm{TV}(P_L,\Psi_L)
    \leq 2\delta(\tilde{s}).
\end{split}
\end{equation}
Averaging over the syndrome distribution of the source DEM, we obtain the logical error rates $P_{\rm fail}^{\rm opt}$ and $P_{\rm fail}^{\Psi}$. By Pinsker's and Jensen's inequalities,
\begin{equation}
\begin{split}
    P_{\rm fail}^{\Psi}-P_{\rm fail}^{\rm opt}
    &\leq\sqrt{2\,\mathbb{E}_{s}[D_{\mathrm{KL}}(P_L\|\Psi_L)]}\\
    &\leq\sqrt{2\,\mathbb{E}_{s}[D_{\mathrm{KL}}(\Phi\|\Psi)]},
\end{split}
\label{eq:ler-kl-bound}
\end{equation}
where $\tilde{s}=Bs$. Thus, minimising $D_{\mathrm{KL}}(\Phi\|\Psi)$ for each syndrome configuration minimises an upper bound on the excess logical error rate incurred by decoding on the target DEM. While this bound may become loose for large systems due to the potentially extensive nature of $D_{\mathrm{KL}}(\Phi\|\Psi)$, it motivates the development of reweighting schemes aimed at reducing the information loss.

Although the above bounds are derived for optimal logical decoding, practical decoders, such as MLE decoders, can be viewed as approximations to the optimal decoder. It is therefore natural to expect that minimising the above bound will also improve the performance of such decoders. We also note that for matchable target DEMs, (approximate) optimal logical decoding can be done efficiently for typical syndromes using the worm decoder~\cite{tobias2026optimaldecodingworm}.

The assumption that $B$ is injective ensures that optimal decoding under the induced posterior is equivalent to optimal decoding on the source DEM. For non-injective $B$, this equivalence need not hold, since information may be lost through the mapping of the syndrome itself. The bounds of \autoref{eq:logical-tv-bound}--\ref{eq:ler-kl-bound} nevertheless continue to hold with optimal decoding on the source DEM replaced by optimal decoding under the induced posterior. Minimising the KL divergence thus still minimises an upper bound on the excess logical error rate. The variational problem of choosing the target weights, which we consider next, is therefore equally well motivated for non-injective syndrome maps.

\subsection{Minimising the cost of a DEM map}\label{sec:variational}

We define the information-optimal weights as those which minimise the (forward) KL divergence between the induced posterior and the target posterior for the observed syndrome, that is
\begin{equation}
  \psi^\ast(\tilde{s})=\arg\min_\psi\ \sum_x\Phi(x\mid \tilde{s})\log\frac{\Phi(x\mid \tilde{s})}{\Psi(x\mid \tilde{s})}.
  \label{eq:variational}
\end{equation}
This divergence is always finite, since $\Psi(x\mid \tilde{s})>0$ whenever $\Phi(x\mid \tilde{s})>0$.

To solve this variational problem, it is convenient to parametrise the target posterior $\Psi$ by the (hyper)edge weights $\theta_e=w_e=\log\frac{\psi_e(0)}{\psi_e(1)}$. It then takes the form
\begin{equation}
  \Psi(x\mid \tilde{s})=\frac{1}{Z(\theta,\tilde{s})}\,e^{-\theta\cdot x}\,\ident[\tilde{H}x=\tilde{s}],
  \label{eq:target_expfam}
\end{equation}
where $\theta\cdot x=\sum_e\theta_ex_e$, and
\begin{equation}
  Z(\theta,\tilde{s})=\sum_x e^{-\theta\cdot x}\,\ident[\tilde{H}x=\tilde{s}]
\end{equation}
is the partition function.

In terms of $\theta$, the divergence takes a simple form. The first term, $\sum_x\Phi(x\mid\tilde{s})\log\Phi(x\mid\tilde{s})$, is independent of $\theta$, while in the second term we have $\log\Psi(x\mid\tilde{s})=-\theta\cdot x-\log Z(\theta,\tilde{s})$ for all configurations in the support of $\Phi(x\mid\tilde{s})$. Substituting this expression, we obtain, up to an additive constant,\begin{equation}
  D_{\mathrm{KL}}(\Phi\|\Psi)=\theta\cdot\mu+\log Z(\theta,\tilde{s}),
\end{equation}
where $\mu_e=\Phi(x_e=1\mid \tilde{s})$ is the marginal of target mechanism $e$ under the induced posterior.

Differentiating, and using $\partial_{\theta_e}\log Z=-\mathbb E_{\Psi}[x_e]$, where $\mathbb E_\Psi$ denotes the expectation over $x\sim\Psi(\cdot\mid \tilde{s})$, gives
\begin{equation}
\begin{aligned}
  \frac{\partial\,D_{\mathrm{KL}}}{\partial\theta_e}&=\mu_e-\mathbb E_{\Psi}[x_e],\\
  \frac{\partial^2\,D_{\mathrm{KL}}}{\partial\theta_e\,\partial\theta_f}&=\mathbb E_{\Psi}[x_ex_f]-\mathbb E_{\Psi}[x_e]\,\mathbb E_{\Psi}[x_f].
\end{aligned}
\end{equation}
The divergence is thus convex in $\theta$, and any stationary point is a global minimum. Setting the gradient to zero gives
\begin{equation}\label{eq:moment_matching}
  \Psi^\ast(x_e=1\mid \tilde{s})=\Phi(x_e=1\mid \tilde{s})\qquad\forall e.
\end{equation}
The information-optimal weights are therefore those for which the target posterior reproduces the marginal of every target mechanism under the induced posterior. In keeping with standard terminology for minimising the forward KL divergence over exponential families~\cite{10.1561/2200000001}, we refer to this as the `moment-matching condition'. Here, the moments being matched are the expectations $\mathbb E[x_e]$, i.e.\ the marginals of the individual target mechanisms.

A useful consequence of the moment-matching condition is that the cost of a DEM map with arbitrary weights decomposes as~\cite{article}
\begin{equation}\label{eq:map_KL_limit}
  D_{\mathrm{KL}}(\Phi\|\Psi)=D_{\mathrm{KL}}(\Phi\|\Psi^\ast)+D_{\mathrm{KL}}(\Psi^\ast\|\Psi).
\end{equation}
The first term is independent of the weights: it is fixed by the chain map and the source noise model, and quantifies the information that is necessarily lost by mapping onto the target DEM. The second term is the excess cost of the chosen weights, which reweighting minimises and which vanishes for the information-optimal weights. The chain map $f_\bullet$ therefore sets a fundamental limit on the information that can be retained by any reweighting scheme, and different chain maps can have different limits.

The results of this subsection were derived by minimising the forward divergence, $D_{\mathrm{KL}}(\Phi\|\Psi)$. An alternative variational objective, also considered in approximate statistical inference~\cite{Minka2005}, is the reverse divergence, $D_{\mathrm{KL}}(\Psi\|\Phi)$. Provided that $A$ is surjective, all results of \autoref{sec:map_cost} hold equally for the reverse divergence, making it similarly well motivated from the perspective of decoding performance. However, the reverse divergence has two drawbacks: it is not in general convex in $\theta$, so a stationary point need not be a global minimum, and its stationary condition does not reduce to a simple moment-matching condition (\appref{sec:reverse-kl}). 

In \appref{sec:stat-phys}, we discuss the interpretation of this variational problem in terms of statistical-mechanical mappings of decoding problems.

\subsection{Solving the moment-matching condition}\label{sec:solving}

The moment-matching condition cannot in general be solved exactly. Evaluating the induced marginals $\Phi(x_e\mid \tilde{s})$ requires a sum over exponentially many source configurations, and similarly for the target marginals $\Psi(x_e\mid \tilde{s})$. Moreover, since each target marginal depends on every weight, the condition must be solved self-consistently. This is made explicit by defining the target cavity of $e$, the probability of observing $\tilde{s}$ under the target prior with $x_e$ held fixed,
\begin{equation}
  \Psi(\tilde{s}\mid x_e=b)=\sum_{x_{-e}}\Psi(x_{-e})\,\ident[\tilde{H}x=\tilde{s}],
  \label{eq:cavity}
\end{equation}
where $x=(b,x_{-e})$, and $\Psi(x_{-e})=\sum_{x_e}\Psi(x)=\prod_{f\neq e}\psi_f(x_f)$ is the target prior on all target mechanisms other than $e$. By Bayes' rule, $\Psi(x_e=b\mid \tilde{s})\propto\psi_e(b)\,\Psi(\tilde{s}\mid x_e=b)$, so the moment-matching condition becomes
\begin{equation}
  \psi^\ast_e(b)\propto\frac{\Phi(x_e=b\mid \tilde{s})}{\Psi^\ast(\tilde{s}\mid x_e=b)}.
  \label{eq:opt-weights}
\end{equation}
Since the cavity depends on the weights of all other target mechanisms, $\psi^\ast$ appears on both sides, making the self-consistency explicit.

The cavity $\Psi(\tilde{s}\mid x_e=b)$ is the likelihood of the syndrome given $x_e=b$ under the target DEM, and so is the evidence about $x_e$ that the target decoder obtains from the syndrome. By Bayes' rule, the decoder combines this likelihood with the weight $\psi_e$, which acts as a prior, to form its marginal. For this marginal to equal the induced posterior marginal, the weight must supply only the information which the cavity lacks. The information-optimal weights therefore carry only the extrinsic information about $x_e$, which the target decoder cannot obtain on its own. A similar principle underlies turbo decoding in classical coding theory, where constituent decoders exchange extrinsic information about individual bits to avoid counting the same information multiple times~\cite{485714,661103}. Without conditioning on the syndrome, the cavity is constant and \autoref{eq:opt-weights} reduces to the prior marginals, $\psi_e(b)=\Phi(x_e=b)$, which are the static weights commonly used in practice.

Since \autoref{eq:opt-weights} cannot in general be solved exactly, we instead approximate the information-optimal weights, while preserving this extrinsic structure. We present two methods for doing so, both of which apply to \emph{any} DEM map. The first uses belief propagation on the \emph{mapping Tanner graph}, in which the extrinsic information about each target mechanism appears naturally as a single message at the BP fixed point (\autoref{sec:bp}). The second uses the target decoder itself, re-estimating the weights from the configuration it returns and feeding them back into the decoder. Its simplest instance has the same structure as existing two-pass correlated matching decoders, but it applies to any target decoder which returns a configuration consistent with the syndrome. Moreover, the framework provides straightforward improvements over current correlated matching schemes (\autoref{sec:correlated-matching}).

\section{Extrinsic BP reweighting}
\label{sec:bp}

In this section, we derive a general BP preprocessing algorithm for approximating the information-optimal weights. We show that, at a fixed point of BP, the resulting weights are such that the BP estimates of the induced and target posterior marginals coincide. In this sense, the marginal matching condition is solved exactly \emph{at the level of BP}. The reweighted target DEM can then be passed to any decoder for the target problem.

Belief propagation (BP) is an iterative message-passing algorithm that approximates the marginals of a distribution factorising over a graph, and is exact when this graph is a tree. BP is itself defined by self-consistency conditions on its messages, with each message conveying only extrinsic information, i.e.\ excluding the information received from its recipient. These two properties make BP a natural tool for approximately solving the moment-matching condition.

Typically, when BP is used for decoding, it is run on the Tanner graph of a single DEM \cite{poulin2008iterativedecodingsparsequantum,Roffe_2020,Old2023generalizedbelief}. Here, however, there are two DEMs, and we want to use the information in the source DEM to choose the weights of the target DEM. We do this by running BP on the mapping Tanner graph, which contains the mechanisms of both DEMs as variables, connected by two types of checks. In \autoref{sec:aug} we introduce this graph, and in \autoref{subsec:bp-solution} we show that BP on it gives weights satisfying the moment-matching condition at the level of BP. 

\subsection{The mapping Tanner graph}
\label{sec:aug}

To estimate the information-optimal weights using BP, it is useful to consider the joint posterior over the source and target mechanisms,
\begin{equation}
\begin{split}
    P(z,x\mid \tilde{s})\propto&
    \prod_h p_h^{z_h}(1-p_h)^{1-z_h}
    \ident[x=Az]\ident[\tilde Hx=\tilde{s}].
\end{split}
    \label{eq:xz_joint_dist}
\end{equation}
Marginalising over $z$ recovers the induced posterior $\Phi(x\mid \tilde{s})$, while marginalising over $x$ recovers $P(z\mid \tilde{s})$, which coincides with the source posterior $P(z\mid s)$ if $B$ is injective.

This distribution can be represented by a Tanner graph with two types of variable nodes, the source mechanisms $z$ and the target mechanisms $x$, and two types of check nodes, which we refer to as map checks and detector checks. We call this the \emph{mapping Tanner graph}.

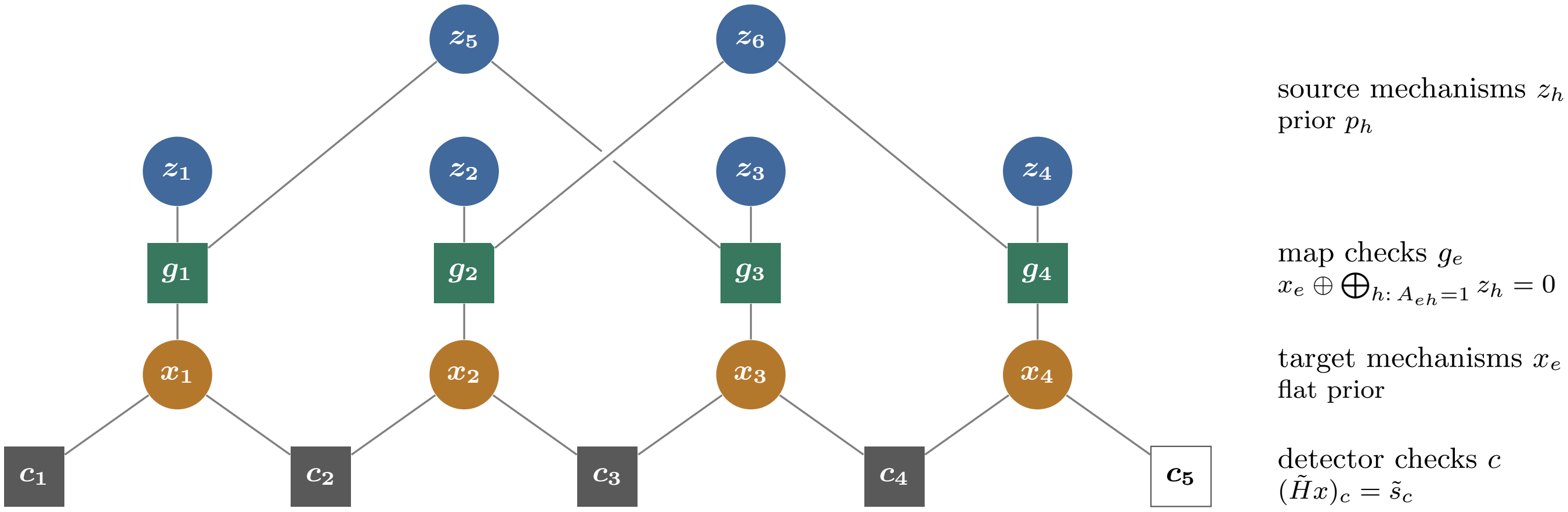
\begin{figure*}[t]
\centering
\resizebox{\textwidth}{!}{%
\begin{tikzpicture}[
    x=1.55cm, y=1.1cm,
    var/.style={
        circle, minimum size=7.5mm,
        inner sep=0pt, font=\small\boldmath
    },
    chk/.style={
        rectangle, minimum size=6.5mm,
        inner sep=0pt, font=\small\boldmath
    },
    mech/.style={var, fill=src, text=white},
    edgev/.style={var, fill=tgt, text=white},
    gchk/.style={chk, fill=meth, text=white},
    dchk/.style={chk, draw=black!65, fill=white},
    lit/.style={chk, fill=black!65, text=white},
    link/.style={semithick, black!50},
    over/.style={
        link, preaction={draw, white, line width=4.5pt}
    },
    note/.style={font=\small, anchor=west, align=left}
]

\definecolor{src}{RGB}{65,105,155}
\definecolor{tgt}{RGB}{180,120,45}
\definecolor{meth}{RGB}{55,120,95}

\node[mech] (z1) at (1,3) {$z_1$};
\node[mech] (z2) at (3,3) {$z_2$};
\node[mech] (z3) at (5,3) {$z_3$};
\node[mech] (z4) at (7,3) {$z_4$};
\node[mech] (z5) at (3,4.3) {$z_5$};
\node[mech] (z6) at (5,4.3) {$z_6$};

\foreach \i/\xx in {1/1,2/3,3/5,4/7}{
    \node[gchk] (g\i) at (\xx,2) {$g_\i$};
    \node[edgev] (x\i) at (\xx,1) {$x_\i$};
}

\foreach \i/\xx in {1/0,2/2,3/4,4/6}{
    \node[lit] (c\i) at (\xx,0) {$c_\i$};
}
\node[dchk] (c5) at (8,0) {$c_5$};

\draw[link]
    (z1)--(g1)
    (z2)--(g2)
    (z3)--(g3)
    (z4)--(g4);

\draw[link]
    (z5)--(g1)
    (z5)--(g3)
    (z6)--(g4);

\draw[over] (z6)--(g2);

\foreach \i in {1,...,4}{
    \draw[link] (g\i)--(x\i);
}

\draw[link]
    (x1)--(c1) (x1)--(c2)
    (x2)--(c2) (x2)--(c3)
    (x3)--(c3) (x3)--(c4)
    (x4)--(c4) (x4)--(c5);

\node[note] at (8.6,3.65) {
    source mechanisms $z_h$\\[-1pt]
    \footnotesize prior $p_h$
};

\node[note] at (8.6,2) {
    map checks $g_e$\\[-1pt]
    \footnotesize
    $x_e \oplus \bigoplus_{h:\,A_{eh}=1} z_h = 0$
};

\node[note] at (8.6,1) {
    target mechanisms $x_e$\\[-1pt]
    \footnotesize flat prior
};

\node[note] at (8.6,0) {
    detector checks $c$\\[-1pt]
    \footnotesize $(\tilde{H}x)_c = \tilde{s}_c$
};

\end{tikzpicture}}
\caption{An example of a mapping Tanner graph for a matchable target DEM. Each of the source mechanisms $z_1,\dots,z_4$ maps onto a single target mechanism, while $z_5$ and $z_6$ map onto pairs of target mechanisms $(x_1,x_3)$ and $(x_2,x_4)$, respectively. The syndrome shown corresponds to $\tilde{s}_{c_5}=1$, with all other detector checks having even parity.}
\label{fig:aug}
\end{figure*}

The source variable nodes $z_h$ are assigned prior probabilities $p_h$, while the target variable nodes $x_e$ are assigned uniform priors ($p_e=1/2$). The map checks enforce $x=Az$, with one check $g_e$ per target mechanism,
\begin{equation}\label{eq:map_check_node}
    g_e:\quad x_e\oplus\bigoplus_{h:\,A_{eh}=1}z_h=0,
\end{equation}
while the detector checks enforce $\tilde Hx=\tilde{s}$, with one check $c$ per detector of the target DEM. Ordering the variables as $(z,x)$, these constraints are collected into a single parity-check matrix,
\begin{equation}
    H_{\mathrm{aug}}=\begin{pmatrix}0 & \tilde H\\ A & I\end{pmatrix},\qquad
    s_{\mathrm{aug}}=\begin{pmatrix}\tilde{s}\\ 0\end{pmatrix},
\end{equation}
whose first block row contains the detector checks and the second the map checks. An example of a mapping Tanner graph is shown in \autoref{fig:aug}.

The key feature of the mapping Tanner graph is that each target variable $x_e$ is connected to a single map check $g_e$ and to the detector checks of the target DEM. The message from $g_e$ to $x_e$ therefore provides a BP estimate of the extrinsic information about $x_e$.

A somewhat related Tanner graph, termed the `augmented Tanner graph', was introduced in Ref.~\cite{Maan_2026} as part of the GARI decoding scheme for quantum LDPC codes. In GARI, the graph is constructed to eliminate 4-cycles involving $Y$-type error mechanisms, facilitating direct decoding by message passing. Here, the graph arises naturally from the chain map between the source and target DEMs, and BP is used only to approximate the information-optimal weights, independently of the choice of target decoder.

\subsection{Belief propagation on the mapping Tanner graph}
\label{subsec:bp-solution}

We now show how BP on the mapping Tanner graph can be used to approximate the information-optimal weights. In particular, we show that these weights are approximated by the messages sent from the map checks $g_e$ to the corresponding target mechanisms $x_e$. 
We first recall the BP update rules.

Consider a Tanner graph with binary variables $y_v$ (in our case, the source and target mechanisms) and parity checks $a$ (the map and detector checks). Each check imposes the constraint $\bigoplus_{u\in\partial a}y_u=\sigma_a$, where $\partial$ denotes the neighbourhood of a node. BP passes messages between variable and check nodes according to the update rules
\begin{align}
  \msg{v}{a}(y_v) &\propto \pi_v(y_v)\prod_{a'\in\partial v\setminus a}\msg{a'}{v}(y_v),
  \label{eq:bp-v2c}\\
  \msg{a}{v}(y_v) &\propto \sum_{y_{\partial a\setminus v}}
     \ident\Big[\textstyle\bigoplus_{u\in\partial a}y_u=\sigma_a\Big]\nonumber\\
     &\qquad\times\prod_{u\in\partial a\setminus v}\msg{u}{a}(y_u),
  \label{eq:bp-c2v}
\end{align}
where $\pi_v$ is the prior on variable $v$. The belief
\begin{equation}
  b_v(y_v)\;\propto\;\pi_v(y_v)\prod_{a\in\partial v}\msg{a}{v}(y_v)
  \label{eq:bp-belief}
\end{equation}
gives an estimate of the marginal distribution of $y_v$, which is exact at a BP fixed point on a tree.

For the mapping Tanner graph, the priors and check parities are read off from \autoref{eq:xz_joint_dist}. The source mechanisms have priors $\pi_{z_h}(1)=p_h$, while the target mechanisms have flat priors, $\pi_{x_e}(b)=\tfrac12$. The map checks impose even parity, $\sigma_{g_e}=0$, while the parities of the detector checks are fixed by the target syndrome, $\sigma_c=\tilde{s}_c$.

First, consider a BP fixed point on the full mapping graph, denoting the messages at this fixed point by a star. The belief of each target mechanism is
\begin{equation}
  b_e^\Phi(b)\propto\msg{g_e}{x_e}^\star(b)
  \prod_{c\in\partial x_e\setminus g_e}\msg{c}{x_e}^\star(b)
  \approx\Phi(x_e=b\mid\tilde{s}).
  \label{eq:belief-x}
\end{equation}
Since $x_e$ has a flat prior, the message from its map check enters the updates \autoref{eq:bp-v2c} and \autoref{eq:bp-belief} in exactly the same way as a prior would. This suggests taking these messages as the weights of the target DEM,
\begin{equation}
  \hat\psi_e(b)=\msg{g_e}{x_e}^\star(b).
  \label{eq:psi-hat}
\end{equation}

Note that with this choice of prior, any BP fixed point of the mapping graph induces a BP fixed point on the Tanner graph of the target DEM. The latter graph is obtained from the mapping graph by removing the map checks and source mechanisms. If we initialise BP on this graph with the fixed-point messages along the $(x,c)$ edges of the mapping graph, the messages remain unchanged under the BP updates, since the prior $\hat\psi_e$ exactly replaces the message from $g_e$ to $x_e$ in the variable-to-check updates.

At this fixed-point,  the beliefs of each target mechanism is
\begin{equation}
  b_e^\Psi(b)\propto\hat\psi_e(b)
  \prod_{c\in\partial x_e}\msg{c}{x_e}^\star(b)
  \approx\Psi(x_e=b\mid\tilde{s}).
  \label{eq:belief-target}
\end{equation}
Substituting \autoref{eq:psi-hat} and comparing with \autoref{eq:belief-x}, we see that $b_e^\Phi(b)=b_e^\Psi(b)$ for every target mechanism. Thus, the weights $\hat\psi$ satisfy the moment-matching condition of \autoref{eq:moment_matching} at the level of BP.

In line with \autoref{eq:opt-weights}, these weights carry the extrinsic information about $x_e$: the message $g_e\to x_e$ in \autoref{eq:belief-x} is exactly the belief that $x_e$ is flipped, \emph{when excluding information about the target detectors}.

In practice, the mapping graph contains cycles, so BP is only approximate and is not guaranteed to converge. We therefore run a fixed number of iterations $T$ and use the messages at the final iteration, even if the fixed-point conditions are not fully satisfied. To suppress oscillations between iterations, we damp the check-to-variable messages according to~\cite{murphy1999loopy}
\begin{equation}
    \log\frac{m(0)}{m(1)}
    \leftarrow
    \alpha\log\frac{m_{\rm old}(0)}{m_{\rm old}(1)}
    +(1-\alpha)\log\frac{m_{\rm new}(0)}{m_{\rm new}(1)},
\end{equation}
where $\alpha$ is the damping parameter. The resulting weights $w_e=\log\frac{\hat\psi_e(0)}{\hat\psi_e(1)}$ depend on the observed syndrome and are recomputed for each shot. The full preprocessing procedure is summarised in \autoref{alg:ebm} and applies to any chain map between DEMs. We refer to this preprocessing scheme as extrinsic belief propagation (EBP), since the resulting weights are BP estimates of the information extrinsic to the target cavity.

\begin{algorithm}[t]
\caption{Extrinsic BP reweighting}
\label{alg:ebm}
\begin{algorithmic}[1]
\Require Source priors $p$; chain map $(A,B)$ onto target DEM $\tilde{H}$; syndrome $s$; number of BP iterations $T$
\Ensure Reweighted target DEM with weights $w$
\State $\tilde{s}\gets Bs$
\State Build the mapping Tanner graph with syndrome $(\tilde{s},0)$, source priors $p$ and flat target priors
\State Initialise all check-to-variable messages to uniform values
\State Run BP for $T$ iterations
\State $\hat\psi_e\gets\msg{g_e}{x_e}^{(T)}$ for all target mechanisms $e$
\State \Return $w_e=\log\frac{\hat\psi_e(0)}{\hat\psi_e(1)}$
\end{algorithmic}
\end{algorithm}

\subsection{Connection to BeliefMatching}
\label{sec:existing-bp}

BeliefMatching~\cite{Higgott_2023} reweights each target mechanism using a BP estimate of the induced posterior marginal $\Phi(x_e=b\mid \tilde{s})$. In light of the moment-matching condition, this amounts to neglecting the target cavity $\Psi(\tilde{s}\mid x_e=b)$ in the denominator. As a result, the information contained in the target cavity is counted twice: once in the weights and once more by the target decoder. Our weights $\hat\psi_e$ instead provide BP estimates of the information extrinsic to the target cavity. In \autoref{sec:BP-numerics}, we show that MWPM with these weights consistently outperforms BeliefMatching, with the gap growing at large distances and low noise rates.

\section{Generalised correlated reweighting}\label{sec:correlated-matching}

We now present a second, equally general approach to approximating the information-optimal weights using the target decoder itself. This is the underlying idea of existing correlated matching schemes, in which a first pass of matching is used to reweight the matching graph before decoding again. Here, we show how such a procedure arises naturally from the moment-matching condition, yielding a generalised correlated decoding scheme applicable to any target decoding problem for which error configurations consistent with the syndrome can be obtained.

The starting point of our derivation is an exact reformulation of the moment-matching condition as an expectation over the target model (\autoref{sec:cm-exact}). Through a series of approximations, we arrive at a practical reweighting scheme (\autoref{sec:cm}), whose relation to existing correlated matching schemes we discuss in \autoref{sec:correlated_comparison}. The derivation also provides a systematic route to refining the scheme, which we explore in \appref{sec:cm-improve}.

\subsection{Information-optimal weights from the target model}
\label{sec:cm-exact}

To develop a reweighting scheme that makes use of the target decoder, we seek to express the information-optimal weights as an expectation over the target model. Recall from \autoref{sec:solving} that
\begin{equation}
  \psi^\ast_e(b)\;\propto\;
  \frac{\Phi(x_e=b\mid\tilde{s})}
  {\Psi^\ast(\tilde{s}\mid x_e=b)}.
\end{equation}
Writing $x_{-e}$ for the configuration of all target mechanisms except $e$, we define the induced and target marginal priors on $x_{-e}$ as
\begin{equation}
  \Phi(x_{-e})=\sum_{x_e}\Phi(x),\qquad
  \Psi^\ast(x_{-e})=\sum_{x_e}\Psi^\ast(x).
\end{equation}
We can then decompose the induced prior as
\begin{equation}
  \Phi(x)=\Phi(x_e\mid x_{-e})\,\Phi(x_{-e}),
\end{equation}
where $\Phi(x_e\mid x_{-e})$ captures the conditional evidence for mechanism $e$ given the configuration of the remaining target mechanisms. For notational convenience, from now on we write $\Phi(b\mid x_{-e})$ for $\Phi(x_e=b\mid x_{-e})$.

Substituting this decomposition into the expression for $\psi^\ast_e$ and multiplying and dividing by the target marginal prior $\Psi^\ast(x_{-e})$, we obtain
\begin{equation}
\begin{aligned}
  \psi^\ast_e(b)
  &\;\propto\;\sum_{x_{-e}}
  \Psi^\ast(x_{-e}\mid x_e=b,\tilde{s})\,
  \Phi(b\mid x_{-e})\,\rho(x_{-e})\\
  &=\;\mathbb E_{\Psi^\ast}\Big[
  \Phi(b\mid x_{-e})\,\rho(x_{-e})
  \,\Big|\,x_e=b,\tilde{s}\Big],
\end{aligned}
\label{eq:importance-form}
\end{equation}
where
\begin{equation}
  \rho(x_{-e})=
  \frac{\Phi(x_{-e})}{\Psi^\ast(x_{-e})}
\label{eq:rho}
\end{equation}
is an importance weight accounting for the difference between the induced and target priors.

Thus, we can express the information-optimal weights in terms of an expectation over the target model, with $\rho$ accounting for the difference between the induced and target priors. Since this expectation itself depends on the choice of weights, \autoref{eq:importance-form} is a self-consistency condition.

In general, evaluating this expectation is intractable, since both the conditional evidence and the importance weight involve sums over exponentially many source configurations. We now show how approximating this expression yields a practical reweighting scheme.
\subsection{Reweighting via target configurations}\label{sec:cm}

To obtain an efficient reweighting scheme, we make three approximations to \autoref{eq:importance-form}. First, we neglect the importance correction by setting $\rho=1$. Second, we truncate the conditional evidence $\Phi(b\mid x_{-e})$ to $\Phi(b\mid x_{N_e})$, where $N_e=\{f\neq e:\ A_{ej}=A_{fj}=1\text{ for some }j\}$ is the set of target mechanisms that share a source mechanism with $e$, and $x_{N_e}$ is the restriction of $x$ to $N_e$. Finally, we drop the conditioning on $x_e=b$ in the expectation, allowing us to use the same set of target configurations to estimate the weights of all target mechanisms. Together, these approximations give the self-consistency condition
\begin{equation}
  \bar\psi_e(b)=\mathbb E_{\bar\Psi}\Big[\Phi(b\mid x_{N_e})\,\Big|\,\tilde{s}\Big],
  \label{eq:cm-update}
\end{equation}
where $\bar\Psi$ is the target model with weights $\bar\psi$. In \appref{sec:cm-improve}, we discuss the implications of these approximations and how they can be systematically relaxed.

For local noise models with bounded connectivity, the truncated conditional evidence $\Phi(b\mid x_{N_e})$ can be computed at a cost independent of system size, although this cost grows exponentially with the size of $N_e$. In \appref{sec:local-evidence}, we derive an exact expression for this quantity and show how its evaluation can be simplified through further approximations, which we use in our numerical implementation in \autoref{sec:cm-numerics}.

The solutions to \autoref{eq:cm-update} are the fixed points of the iteration
\begin{equation}\label{eq:expectatoin_iteratin}
  \psi^{(t+1)}_e(b)=\mathbb E_{\Psi^{(t)}}\Big[\Phi(b\mid x_{N_e})\,\Big|\,\tilde{s}\Big],
\end{equation}
where $\Psi^{(t)}$ is the target model with weights $\psi^{(t)}$. A natural choice of initial weights is given by the marginal probabilities of the induced prior,
\begin{equation}
  \psi^{(0)}_e(1)=\Phi_e(1)=\tfrac12\Big(1-\prod_{h:\,A_{eh}=1}(1-2p_h)\Big).
  \label{eq:static-weights}
\end{equation}

Evaluating the expectation in \autoref{eq:expectatoin_iteratin} at each step is however still in general intractable. We therefore approximate it by an average over $N$ error configurations $x^{(1)},\dots,x^{(N)}$ obtained from the target decoder with weights $\psi^{(t)}$ and syndrome $\tilde{s}$, giving the update rule
\begin{equation}
  \psi^{(t+1)}_e(b)=\frac1N\sum_{n=1}^N\Phi\big(b\mid x^{(n)}_{N_e}\big).
  \label{eq:cm-iteration}
\end{equation}
If the configurations are sampled faithfully from the target posterior, the update rule \autoref{eq:cm-iteration} recovers \autoref{eq:expectatoin_iteratin} in the limit $N\to\infty$.

Importantly, in this reweighting scheme we need not sample faithfully from the target posterior, but can instead use the error configurations returned by the target decoder as heuristic samples. The construction is therefore applicable to \emph{any} target decoder that returns error configurations consistent with the syndrome. After $T$ reweighting steps, the syndrome is decoded on the target DEM with the resulting weights $\psi^{(T)}$, typically using the same decoder as was used to obtain the error configurations. The reweighting procedure is summarised in \autoref{alg:cm}.

The simplest example of this scheme is to take a matchable target DEM, set $N=1$, and use the error configuration returned by MWPM with the current weights. Taking $T=1$ then gives a decoder with the same structure as existing two-pass correlated matching decoders~\cite{fowler2013optimalcomplexitycorrectioncorrelated}, while taking $T>1$ gives a multi-pass decoder. There is however a difference between how the weights are updated in our scheme and in existing correlated matching schemes, which we discuss in \autoref{sec:correlated_comparison}.

For $N>1$, the target configurations can be obtained either by sampling from the target posterior, for example using the worm algorithm for matchable DEMs~\cite{tobias2026optimaldecodingworm}, or through ensembling~\cite{shutty2024efficientnearoptimaldecodingsurface}, in which heuristic samples are generated by repeated MLE decoding with independently perturbed weights. In \appref{sec:ensemble}, we use the above reweighting scheme to derive a variant of ensembled correlated matching in which information is shared between ensemble members at the reweighting stage.

The reweighting scheme derived in this section follows from minimising the forward KL divergence. In \appref{sec:reverse-kl}, we apply the same three approximations to the stationary condition of the reverse KL divergence, which gives an analogous reweighting scheme in which the arithmetic mean in \autoref{eq:cm-iteration} is replaced by a geometric mean,
\begin{equation}
  \psi_e^{(t+1)}(b)\propto\left(\prod_{n=1}^{N}\Phi\big(b\mid x_{N_e}^{(n)}\big)\right)^{1/N}.
  \label{eq:cm-iteration-reverse}
\end{equation}
For $N=1$, both update rules reduce to $\psi_e^{(t+1)}(b)=\Phi\big(b\mid x_{N_e}^{(1)}\big)$, so the forward and reverse divergences lead to the same single-configuration two-pass and multi-pass correlated decoders. For $N>1$, however, they differ in how the evidence from different configurations is combined.

\par
\begin{algorithm}[t]
\caption{Generalised correlated reweighting}
\label{alg:cm}
\begin{algorithmic}[1]
\Require Source priors $p$; chain map $(A,B)$ onto target DEM $\tilde H$; syndrome $s$; target decoder; number of reweighting steps $T$; configurations per step $N$
\Ensure Reweighted target DEM with weights $w$
\State $\tilde{s}\gets Bs$
\State $\psi^{(0)}_e\gets\Phi_e(1)$ for all $e$
\For{$t=0,\dots,T-1$}
  \State Obtain $N$ configurations $x^{(1)},\dots,x^{(N)}$ using the target decoder with weights $\psi^{(t)}$ and syndrome $\tilde{s}$
  \State $\displaystyle\psi^{(t+1)}_e\gets\frac{1}{N}\sum_{n=1}^{N}\Phi\big(x_e=1\mid x^{(n)}_{N_e}\big)$ for all $e$
  \Comment{\appref{sec:local-evidence}}
\EndFor
\State \Return $\displaystyle w_e=\log\frac{1-\psi^{(T)}_e}{\psi^{(T)}_e}$ for all $e$
\end{algorithmic}
\end{algorithm}

\subsection{Connection to conventional correlated matching}
\label{sec:correlated_comparison}
We now compare our reweighting scheme with the correlated matching scheme introduced by Fowler~\cite{fowler2013optimalcomplexitycorrectioncorrelated}, which underlies the correlated matching decoder implemented in PyMatching. The key difference between the two schemes is that Fowler's scheme reweights an edge when there is evidence for the presence of a correlated error, but leaves its weight unchanged when there is evidence for its absence. We therefore refer to our scheme as full conditional reweighting (FCR).

This distinction is most easily understood by considering the surface code under depolarising noise with perfect syndrome measurements, where the target DEM consists of disjoint $X$ and $Z$ decoding graphs. Let $e$ and $f$ be the two edges associated with a given qubit, such that $e$ is flipped by a $Z$ or $Y$ error and $f$ by an $X$ or $Y$ error. Denoting the first-pass matching solution by $\hat{x}$, the reweighting rule derived in this work gives
\begin{equation}
  \psi_f(1)=
  \begin{cases}
    \Phi(x_f=1\mid x_e=1)=\frac{1}{2}, & \hat{x}_e=1,\\[4pt]
    \Phi(x_f=1\mid x_e=0)=\frac{p}{3-2p}, & \hat{x}_e=0.
  \end{cases}
\end{equation}
This coincides with the correlated decoding scheme used in Ref.~\cite{tobias2026optimaldecodingworm}.
In contrast, the conventional correlated matching scheme gives
\begin{equation}
  \psi_f^{\mathrm{CM}}(1)=
  \begin{cases}
    \Phi(x_f=1\mid x_e=1)=\frac{1}{2}, & \hat{x}_e=1,\\[4pt]
    \Phi_f(1)=\frac{2p}{3}, & \hat{x}_e=0.
  \end{cases}
\end{equation}
The two schemes therefore differ only when $e$ is unmatched, in which case our scheme increases the weight of $f$ relative to its static value, reflecting the reduced probability of a $Y$ error conditioned on $x_e=0$. The resulting change in the log-likelihood ratio $w_f$ is $O(1)$ even in the low-noise limit. Since this change applies to a fraction $1-O(p)$ of the target mechanisms in a typical first-pass matching solution, it can have a noticeable effect on decoding performance.

The same distinction carries over to more general correlated decoding problems, including decoding under circuit-level noise. By reweighting according to the conditional distribution $\Phi(x_f\mid x_{N_f})$, our scheme accounts for the information conveyed by both the presence and absence of neighbouring error mechanisms. In \autoref{sec:cm-numerics}, we show that FCR consistently outperforms correlated PyMatching.

\section{Numerical results for extrinsic BP reweighting}
\label{sec:BP-numerics}

We now numerically demonstrate the utility of extrinsic belief propagation (EBP), introduced in \autoref{sec:bp}, across a range of codes, DEM maps and target decoders. In each case, we use BP on the mapping Tanner graph to compute the syndrome-dependent weights of \autoref{eq:psi-hat}, and decode the reweighted target DEM using MWPM for the surface code, Chromobius for the colour code, and Relay-BP and Tesseract for the gross code. For the surface code, we also compare EBP with existing correlated decoding schemes, including BeliefMatching, which similarly uses BP to reweight the matching graphs.

Throughout this section, we use a damping factor of $\alpha=0.5$ for EBP. Only the weights of the target DEM are modified, leaving the subsequent decoding algorithm unchanged. Unless otherwise stated, comparisons between decoders are made on the same set of shots.

\paragraph{Surface code.} We first consider $X$-memory experiments with the rotated surface code under uniform circuit-level depolarising noise, with $d$ rounds of syndrome extraction, for odd distances $d=5,\dots,17$ across a range of noise rates. The source DEM is mapped onto separate $X$ and $Z$ matching graphs, and we compare correlated MWPM (as implemented in PyMatching \cite{higgott2021pymatchingpythonpackagedecoding}), BeliefMatching~\cite{Higgott_2023}, and MWPM with EBP preprocessing (EBP-MWPM), using $T=20$ iterations of damped BP.

\begin{figure}[t]
    \centering
    \includegraphics[width=\linewidth]{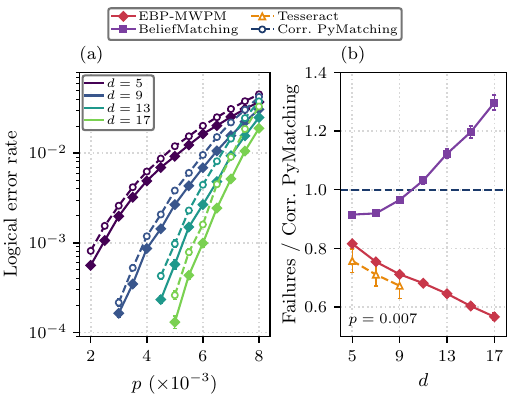}
\caption{Rotated surface code under uniform circuit-level depolarising noise with $d$ rounds of syndrome extraction. (a) Logical error rate vs. physical error rate for EBP-MWPM and correlated PyMatching ($6\times10^4$--$6\times10^5$ shots per point). (b) Number of logical failures relative to correlated PyMatching vs. code distance at $p=7\times10^{-3}$ for EBP-MWPM, BeliefMatching and Tesseract ($(3$--$4)\times10^5$ shots per point, except Tesseract with $(1.0$--$1.4)\times10^4$ shots per point). Tesseract decodes the full DEM using the long-beam settings of Ref.~\cite{beni2025tesseract}. Error bars are paired standard errors.}
\label{fig:sc_BP_data}
\end{figure}

\autoref{fig:sc_BP_data}(a) shows the logical error rates of EBP-MWPM and correlated PyMatching. EBP-MWPM outperforms correlated PyMatching throughout, with the relative improvement growing with increasing distance and decreasing noise rate, reaching a factor of two reduction in logical error rate at $d=17$.

In \autoref{fig:sc_BP_data}(b), we compare the performance of the different decoding schemes relative to correlated PyMatching vs. code distance at $p=0.007$. Of particular interest is the comparison between BeliefMatching and EBP-MWPM, both of which use BP to reweight the same matching graphs and hence have comparable additional computational overhead compared to `bare' matching. As discussed in \autoref{sec:existing-bp}, BeliefMatching constructs the target weights from posterior marginals, whereas EBP uses the extrinsic messages entering the target mechanisms on the mapping Tanner graph. Relative to correlated PyMatching, the reduction in logical error rate achieved by EBP-MWPM grows with distance, whereas BeliefMatching performs worse at large distances. These results highlight the importance of avoiding the double counting of information when constructing the target weights.

\paragraph{Colour code.} We next consider the superdense colour code circuits of Ref.~\cite{gidney2023newcircuitsopensource} in $X$-memory experiments under uniform circuit-level depolarising noise, with $d$ rounds of syndrome extraction, for odd distances $d=5,\dots,13$. We compare the standard implementation of Chromobius with Chromobius using EBP preprocessing (EBP-Chromobius), with $T=20$ iterations of damped BP.
Since Chromobius itself is very fast, BP preprocessing dominates the runtime of EBP-Chromobius. In our current implementation, which has not been highly optimised for speed,  the preprocessing step dominates the runtime and increases the total decoding time by a factor of approximately 200--500.

Chromobius by default discards mechanisms it cannot decompose into its matching graphs. Removing these gives a reduced DEM, which we take as the source DEM in our framework. The target DEM separates into disjoint $X$ and $Z$ components. Although only the $X$ component is decoded, we perform EBP on the full mapping Tanner graph, including both target components. The resulting $X$ weights therefore incorporate information from the $Z$ syndrome.

\begin{figure}[t]
    \centering
    \includegraphics[width=\linewidth]{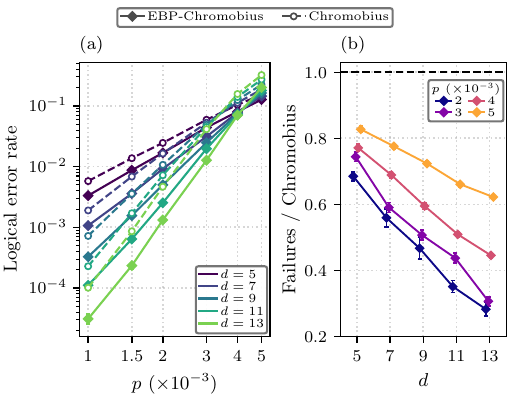}
\caption{Superdense colour code in $X$-memory experiments under uniform circuit-level depolarising noise, with $d$ rounds of syndrome extraction. (a) Logical error rate as a function of physical error rate for Chromobius and EBP-Chromobius. (b) Number of logical failures relative to Chromobius as a function of code distance for several physical error rates. Each point uses $4\times10^4$--$10^6$ shots.
}
    \label{fig:chromobius_BP_data}
\end{figure}

In \autoref{fig:chromobius_BP_data}(a), we compare the logical error rates of Chromobius and EBP-Chromobius across a range of distances and noise rates. EBP-Chromobius outperforms Chromobius throughout. As shown in \autoref{fig:chromobius_BP_data}(b), the improvement grows with increasing distance and decreasing noise rate, with EBP reducing the logical error rate by a factor of 3--4 at $d=13$ for $p\leq 3\times10^{-3}$. This is achieved solely by reweighting the target DEM, without modifying the underlying decoding algorithm.

\paragraph{Gross code.} Finally, we consider the $[[144,12,12]]$ gross \cite{Bravyi_2024} code in $Z$-memory experiments under uniform circuit-level depolarising noise, with 12 rounds of syndrome extraction. As for the colour code, the target DEM separates into disjoint $X$ and $Z$ components, and only the $Z$ component is decoded. We perform EBP on the full mapping Tanner graph, using $T=5$ iterations of damped BP. For both Relay-BP (using the settings of Ref.~\cite{müller2025improvedbeliefpropagationsufficient}) and Tesseract (using the long-beam settings), we compare decoding the $Z$ component of the target DEM with and without EBP preprocessing. A shot is counted as successful only if all 12 logical observables are decoded correctly. In our implementation, which has not been optimised for speed, BP preprocessing takes approximately $0.1$\,s per shot. However, in these settings, EBP typically reduces the runtime of the target decoder. Over the noise rates considered, the total decoding time with EBP ranges from $0.3$ to $3$ times that of Relay-BP alone, and from $0.9$ to $2$ times that of Tesseract alone, with the preprocessing cost dominating at low noise rates and the reduced decoding time dominating at higher noise rates.

\begin{figure}[t]
    \centering
    \includegraphics[width=\linewidth]{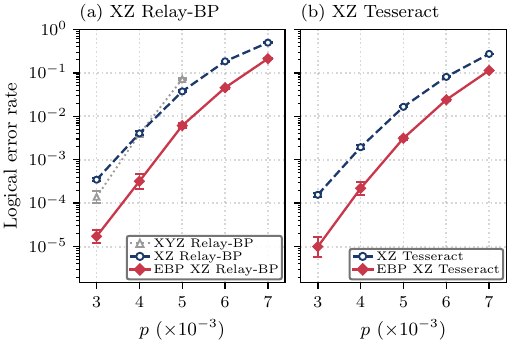}
\caption{$Z$-memory experiments with the gross code under uniform circuit-level depolarising noise, with 12 rounds of syndrome extraction. Logical error rate vs. physical error rate for (a) Relay-BP and (b) Tesseract (using the long-beam settings of \cite{beni2025tesseract}), with (solid) and without (dashed) EBP preprocessing ($5\times10^3$--$6\times10^5$ shots per point). The XYZ Relay-BP data are taken from the repository accompanying Ref.~\cite{müller2025improvedbeliefpropagationsufficient} ($5\times10^3$--$10^5$ shots per point).}
    \label{fig:gross_BP_data}
\end{figure}

In \autoref{fig:gross_BP_data}(a) and (b), we show the results for Relay-BP and Tesseract, respectively. For both decoders, EBP reduces the logical error rate at every noise rate considered, with reductions by factors of approximately $20$ and $16$, respectively, at $p=3\times10^{-3}$. These results demonstrate the utility of EBP beyond matching-based decoders, with larger relative improvements than those observed for the surface and colour codes.

\section{Numerical results for generalised correlated reweighting}
\label{sec:cm-numerics}

We now demonstrate the generalised correlated reweighting scheme of \autoref{sec:correlated-matching}, using MWPM as the target decoder. We refer to the resulting decoder as full conditional reweighting (FCR)-MWPM, to distinguish it from conventional correlated matching (\autoref{sec:correlated_comparison}). 
We note that the two schemes differ only in how the matching solutions are used to reweight the target DEM, but FCR-MWPM makes more complete use of the available information at essentially the same computational cost. We consider three instances of the scheme: two-pass correlated matching, multi-pass correlated matching, and ensemble-averaged reweighting.

Throughout this section, we consider the rotated surface code under uniform circuit-level depolarising noise, using memory-$X$ circuits. The local evidence $\Phi(b\,|\,x_{N_e})$ is computed using the factorised approximation of \appref{sec:conditional_factorised}, and comparisons between decoders are made on the same set of shots.

\begin{figure}[]
\centering
    \includegraphics[width=\linewidth]{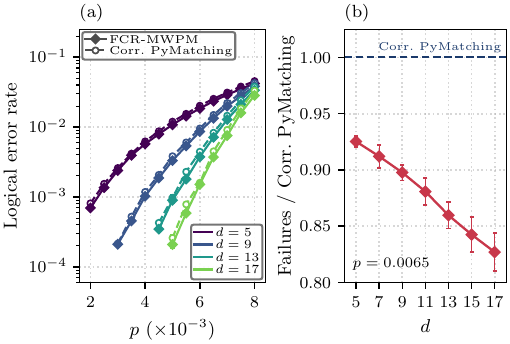}
\caption{Two-pass correlated matching for the rotated surface code under uniform circuit-level depolarising noise, with $d$ rounds of syndrome extraction. (a) Logical error rate as a function of physical error rate for correlated MWPM (dashed) and FCR-MWPM (solid), using $6\times10^4$--$6\times10^5$ shots per point. (b) Number of logical failures of FCR-MWPM relative to correlated MWPM as a function of code distance, using $(3$--$4)\times10^5$ shots per point. All decoders are evaluated on the same shots.
}
    \label{fig:twopass}
\end{figure}

\paragraph{Two-pass correlated matching.}
We compare our reweighting scheme with the correlated matching scheme introduced by Fowler~\cite{fowler2013optimalcomplexitycorrectioncorrelated}, which underlies the correlated matching decoder implemented in PyMatching. As shown in \autoref{fig:twopass}(a), FCR-MWPM reduces the logical error rate at every distance and noise rate considered. In \autoref{fig:twopass}(b), we examine the distance dependence of the relative improvement over correlated PyMatching at $p=0.0065$, finding that it increases with distance, reaching approximately $17\%$ at $d=17$.

\paragraph{Multi-pass correlated matching.}
We next investigate the effect of reweighting the target DEM multiple times before decoding, using the iterative scheme of \autoref{sec:cm}. When using a single error configuration per update, we observe oscillations in the decoding success rate between successive passes. To suppress these oscillations we introduce a damped variant of the update rule,
\begin{equation}
    \psi^{(t+1)}_e(b) = \alpha\,\psi^{(t)}_e(b) + (1-\alpha)\,\Phi\big(b\,\big|\,\hat x^{(t)}_{N_e}\big),
    \label{eq:damped-cm}
\end{equation}
with $\alpha=1/2$. Note that, when using exact posterior expectations, the damped and undamped variants of \autoref{eq:cm-iteration} have identical fixed points, satisfying \autoref{eq:cm-update}.

\begin{figure}[t]
    \centering
    \includegraphics[width=0.8\linewidth]{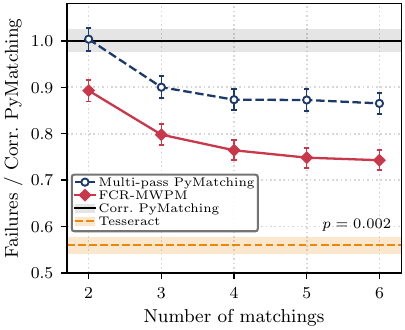}
\caption{Multi-pass FCR-MWPM and multi-pass correlated PyMatching, with damped weight updates (\autoref{eq:damped-cm}, $\alpha=1/2$), for the rotated surface code under uniform circuit-level depolarising noise, with $d=7$, $p=0.002$ and $d$ rounds of syndrome extraction, from $1\times10^{7}$ shots. Tesseract is run on the full DEM with the long-beam settings of Ref.~\cite{beni2025tesseract}.}
    \label{fig:multipass}
\end{figure}

The results are shown in \autoref{fig:multipass}. For both reweighting schemes, further passes reduce the logical error rate. Multi-pass FCR-MWPM consistently outperforms multi-pass correlated PyMatching, achieving a reduction in logical error rate of approximately $26\%$ relative to conventional two-pass correlated matching after six passes.

\paragraph{Ensemble-averaged reweighting.}
We now compare Harmony~\cite{shutty2024efficientnearoptimaldecodingsurface} with ensembled FCR-MWPM, an ensembling scheme derived from the generalised correlated reweighting framework of \autoref{sec:cm}. Harmony performs $N$ independent runs of two-pass correlated matching, perturbing the weights before each matching and pooling the resulting $N$ solutions to determine the decoding outcome.

In ensembled FCR-MWPM, we instead treat the $N$ first-pass matching solutions as heuristic samples from the target posterior and reweight the target DEM by averaging the local conditional probabilities over all $N$ samples. We then obtain a further $N$ matching solutions by perturbing the updated weights. Both schemes therefore use $2N$ matchings, and in each case the final $N$ solutions are pooled to determine the decoding outcome. The ensembling scheme and the three pooling methods we consider are described in more detail in \appref{sec:ensemble}.

Following Ref.~\cite{shutty2024efficientnearoptimaldecodingsurface}, we use the rotated surface code with $d=7$, $p=0.008$ and $2d$ rounds of syndrome extraction. Both schemes use identical weight perturbations and hyperparameters, taken from the same reference.

\begin{figure}[t]
    \centering
    \includegraphics[width=\linewidth]{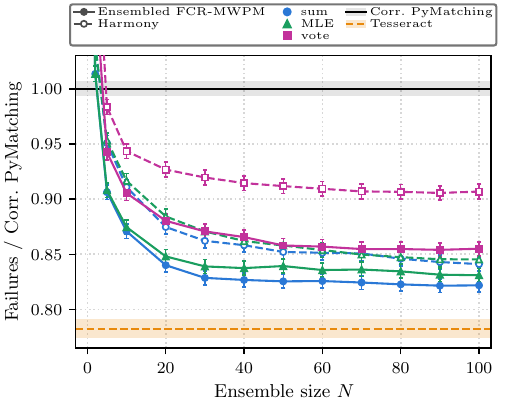}
\caption{Ensembled FCR-MWPM and Harmony for the rotated surface code under uniform circuit-level depolarising noise, with $d=7$, $p=0.008$ and $2d$ rounds of syndrome extraction, as in Ref.~\cite{shutty2024efficientnearoptimaldecodingsurface}, from $3\times10^{5}$ shots. Tesseract is run on the full DEM with the long-beam settings of Ref.~\cite{beni2025tesseract}.}   \label{fig:ensembles}
\end{figure}

The results are shown in \autoref{fig:ensembles}. Ensembled FCR-MWPM outperforms Harmony for all three pooling strategies, requiring only $10$--$30$ ensemble members to achieve the logical error rate that Harmony achieves with $100$ members. Ensemble-averaged reweighting therefore makes substantially more efficient use of a fixed number of matchings.
\section{Discussion}

In this work, we have developed a general framework for correlated decoding based on mappings between detector error models. Within this framework, correlated reweighting is formulated as a variational problem: the target weights are chosen to minimise the KL divergence between the induced and target posteriors. This gives a simple characterisation of the information-optimal choice of weights in terms of a moment-matching condition: the target posterior must reproduce the marginals of the induced posterior (\autoref{eq:moment_matching}).

Using this framework, we have derived two general and efficient numerical schemes to approximate information-optimal reweighting. The first, extrinsic belief propagation (EBP), uses BP on a mapping Tanner graph and is independent of the choice of target decoder (\autoref{sec:bp}). The second estimates the weights using error configurations obtained from the target decoder itself, generalising existing multi-pass schemes for correlated decoding (\autoref{sec:correlated-matching}). Both schemes apply to arbitrary DEM maps, provided in the latter case that representative error configurations can be obtained from the target model. Across a range of codes, DEM maps and target decoders, we have demonstrated how our variational framework can be used both to improve existing correlated decoding schemes and to derive new ones.

Both reweighting schemes presented in this work leave significant scope for further improvements in decoding performance. For EBP, the accuracy of the BP approximation could be improved by further transforming the mapping Tanner graph to eliminate short cycles~\cite{Maan_2026}, or by incorporating corrections to ordinary BP on loopy graphs, for example through generalised belief propagation~\cite{Yedidia2000GeneralizedBP} or cluster expansions~\cite{midha2026beyond,PhysRevE.73.065102,chertkov2006loopcalculushelpsimprove}. There is also scope for optimising the hyperparameters of the existing scheme, e.g. the damping parameter, which we set heuristically to $\alpha=1/2$ in our numerical experiments.

For generalised correlated reweighting, the variational derivation provides a systematic means of relaxing the approximations underlying the reweighting rule, as discussed in \appref{sec:cm-improve}. It would be interesting to investigate the effect on decoding performance of each approximation individually. There is also scope for improving the use of error configurations returned by the target decoder when these are not representative samples of the target posterior. For example, one could introduce a hyperparameter controlling the strength with which the conditional evidence enters the weight updates.

Since both reweighting schemes apply to arbitrary DEM maps, they can be used to construct correlated decoders for new decoding problems without the need to devise problem-specific reweighting rules. A particularly promising direction is the decoding of logical circuits involving transversal gates. Correlated decoding schemes that exploit error propagation through transversal gates have been shown to substantially reduce the space-time cost of fault-tolerant computation~\cite{PhysRevLett.133.240602,zhou2025lowoverhead}.
Our framework provides a systematic means of accounting for the correlations neglected when mapping the decoding problem of a logical circuit onto an effective simpler problem.

Throughout this work, we have optimised the target weights for a fixed DEM map. However, there is generally freedom in the choice of map, and different maps may yield different decoding performance even at their respective information-optimal weights. Our variational framework provides a starting point for the more challenging problem of jointly optimising the DEM map ($f_\bullet$) and target weights subject to constraints on decoding complexity. The map could also be made syndrome-dependent, adapting the structure of the target DEM to retain the correlations most relevant to each decoding instance.

A separate question is whether the information-optimal weights are necessarily the best choice for decoding. In this work, we have chosen to minimise the forward KL divergence between the induced and target posteriors (\autoref{eq:variational}), independently of the decoding strategy used on the target DEM. While we believe the KL divergence is a well-motivated metric in general, given a specific choice of target decoder the weights which minimise it need not be those which minimise the logical error rate. For example, for MLE decoding, one may instead seek weights for which the most likely errors under the source and target posteriors belong to the same logical class, without requiring the target posterior to closely approximate the induced posterior as a whole.
This motivates the consideration of alternative divergence measures, such as those interpolating between the forward and reverse KL divergences studied in approximate statistical inference~\cite{Minka2005}. It would be interesting to investigate what conditions on the target weights arise from such choices, and whether these lead to correlated reweighting schemes with improved decoding performance.

More broadly, our framework provides a common starting point for deriving correlated reweighting schemes, independently of the code, noise model and choice of target decoder. This gives a systematic route to developing correlated decoders for new DEM maps.

\vspace{1em}

\textit{Note added.---} During finalization of this manuscript, we became aware of concurrent work by Zhang et al.~\cite{zhang2026fastaccuratecorrelateddecoding}, who introduce Bayesian sector decoupling (BSD), an efficient BP-based preprocessing scheme for split-sector decoding, and who similarly identify the double counting of syndrome information in BeliefMatching. Within our framework, BSD can be understood as restricting inference to part of the mapping Tanner graph, such that the weights of the $Z$ component, for example, are conditioned only on the syndrome of the $X$ component. In contrast, EBP takes the full syndrome into account when approximating the information-optimal weights and applies to arbitrary DEM maps.

\section*{Acknowledgments}
We thank Oscar Higgott, Vedika Khemani, David Long, Matt McEwen and Rahul Sahay for useful discussions, and Nikolas Breuckmann for collaboration on related earlier work.
Z.T. acknowledges funding through Vedika Khemani, who acknowledges support from the Office of Naval Research Young Investigator Program (ONR YIP) under Award Number N000142412098.
B.P. acknowledges funding from the Leverhulme Trust via a Leverhulme-Peierls Fellowship at the University of Oxford (Grant Number LIP-202-014).

\vspace{1em}
\emph{AI disclosure}: The authors formulated the research questions, developed the algorithms and designed the numerical experiments. We used ChatGPT and Claude models to assist with the literature review, numerical work, refinement of mathematical arguments and preparation of the manuscript and its figures. The authors take full responsibility for the contents of this manuscript.

\vspace{1em}

\textbf{Code and Data availability}---The code and data will be made available in a public repository soon. It will already be provided upon reasonable request.

\bibliography{references}

\appendix

\section{The reverse KL divergence}
\label{sec:reverse-kl}

An alternative to the variational problem of \autoref{eq:variational} is to minimise the reverse KL divergence,
\begin{equation}
    \psi^\ast=\arg\min_\psi\ D_{\mathrm{KL}}\big(\Psi(\cdot\mid \tilde{s})\,\big\|\,\Phi(\cdot\mid \tilde{s})\big).
    \label{eq:reverse_KL}
\end{equation}
The reverse divergence is finite only if every configuration $x$ satisfying $\tilde{H}x=\tilde{s}$ lies in the image of $A$. This condition is satisfied if $A$ is surjective. Furthermore, unlike the forward divergence, the reverse divergence is not in general convex in $\theta$, so a stationary point need not be a global minimum.

Differentiating the reverse divergence with respect to $\theta_e$ and setting the derivative to zero gives the stationary condition
\begin{equation}
    \sum_f \mathrm{Cov}_{\Psi}(x_e,x_f)\theta_f
    =-\mathrm{Cov}_{\Psi}(x_e,\log\Phi(x)),
    \label{eq:mf-normal}
\end{equation}
where $\mathrm{Cov}_{\Psi}$ denotes the covariance with respect to $\Psi(\cdot\mid \tilde{s})$. Unlike the moment-matching condition obtained from the forward divergence, this condition involves expectations of the generally intractable quantity $\log\Phi(x)$.

Nevertheless, we can express \autoref{eq:mf-normal} in a form analogous to the self-consistency condition derived in \autoref{sec:cm-exact}. Using the identity
\begin{equation}
\begin{split}
    \mathrm{Cov}_{\Psi}(x_e,g(x))
    ={}&\mathrm{Var}_{\Psi}(x_e)\Big(
    \mathbb{E}_{\Psi}[g(x)\mid x_e=1,\tilde{s}]\\
    &-\mathbb{E}_{\Psi}[g(x)\mid x_e=0,\tilde{s}]\Big),
\end{split}
\end{equation}
and separating the $f=e$ term in \autoref{eq:mf-normal}, we obtain
\begin{equation}
    \psi_e^\ast(b)\propto
    \exp\left(
    \mathbb{E}_{\Psi^\ast}\left[
    \log\left(\Phi(b\mid x_{-e})\rho(x_{-e})\right)
    \,\middle|\,x_e=b,\tilde{s}
    \right]\right),
    \label{eq:reverse-self-consistency}
\end{equation}
where $\rho(x_{-e})=\Phi(x_{-e})/\Psi^\ast(x_{-e})$, as in \autoref{sec:cm-exact}.

Applying the same three approximations as in \autoref{sec:cm} gives the self-consistency condition
\begin{equation}
    \bar{\psi}_e(b)\propto
    \exp\left(
    \mathbb{E}_{\bar{\Psi}}\left[
    \log\Phi(b\mid x_{N_e})
    \,\middle|\,\tilde{s}
    \right]\right),
\end{equation}
where $\bar{\Psi}$ is the target model with weights $\bar{\psi}$.

Using this, we can construct an iterative reweighting scheme by approximating the expectation at each step using $N$ error configurations $x^{(1)},\dots,x^{(N)}$ obtained from the target decoder with weights $\psi^{(t)}$ and syndrome $\tilde{s}$. This gives the update rule
\begin{equation}
    \psi_e^{(t+1)}(b)\propto
    \left(\prod_{n=1}^{N}
    \Phi\big(b\mid x^{(n)}_{N_e}\big)\right)^{1/N},
\end{equation}
in which the arithmetic mean of the conditional evidence in \autoref{eq:cm-iteration} is replaced by a geometric mean.

For $N=1$, the forward and reverse divergences thus yield the same update rule. We leave a numerical comparison of arithmetic and geometric averaging for $N>1$ to future work.

\section{Connections to statistical physics}\label{sec:stat-phys}
It is well known that decoding problems can be mapped onto disordered statistical-mechanics models~\cite{Dennis_2002,Chubb_2021}. The spin degrees of freedom correspond to redundancies of the DEM, i.e.\ sets of error mechanisms that together trigger no detector and flip no logical observable. Each error mechanism gives rise to an interaction between the spins associated with the redundancies in which it appears. The strength of this interaction is set by the weight of the error mechanism, while its sign depends on the observed syndrome and the logical sector. Optimal decoding then corresponds to comparing the free energies of the logical sectors, and MLE decoding to finding a ground state.

In this picture, the induced and target posteriors define two models with the same spin degrees of freedom but different couplings. The correlations between target error mechanisms induced by the DEM map give rise to additional interaction terms that are absent from the Hamiltonian of the target model. The process of reweighting then corresponds to renormalising the couplings of the target model to compensate for the interactions that have been neglected. Since the reweighting is syndrome-dependent, the information-optimal couplings depend on the particular realisation of the quenched disorder. The moment-matching condition of \autoref{eq:moment_matching} translates into matching the expectation values of the interaction terms retained in the target model to those under the induced model.

The construction of effective Hamiltonians through variational principles is well established in statistical physics. While conventional mean-field theory is based on minimising the reverse KL divergence, minimisation of the forward KL divergence is central to the inverse Ising problem~\cite{Nguyen_2017}, where the aim is to infer an effective Hamiltonian from observed statistical behaviour. The variational framework developed here employs the same principle in the context of decoding.

\section{Systematic refinements of the reweighting scheme}\label{sec:cm-improve}

We now examine in more detail the three approximations made in \autoref{sec:cm} to obtain \autoref{eq:cm-update} from the exact self-consistency condition \autoref{eq:importance-form}. For each approximation, we discuss what information is neglected and how this information can be recovered at additional computational cost.

\paragraph{Neglecting the importance correction.} Setting $\rho=1$ replaces the marginal prior $\Phi(x_{-e})$ by the product prior $\Psi(x_{-e})$, while retaining the conditional evidence $\Phi(x_e\mid x_{-e})$. At the static weights (\autoref{eq:static-weights}), this amounts to neglecting the correlations among all target mechanisms other than $e$. The consequence of this approximation is that the fixed point satisfies a different moment-matching condition,
\begin{equation}
  \bar\Psi(x_e=b\mid \tilde{s})=T_e(x_e=b;\bar\psi),
  \label{eq:tilted-fixed-point}
\end{equation}
where $T_e$ is the modified posterior
\begin{equation}
  T_e(x;\psi)\propto\Phi(x_e\mid x_{-e})\,\Psi(x_{-e})\,\ident[\tilde{H}x=\tilde{s}].
  \label{eq:tilted}
\end{equation}
Thus, rather than matching the marginals of the induced posterior, we match the marginal of each target mechanism $e$ to that of a different modified posterior $T_e$. Each modified posterior retains the conditional dependence of $x_e$ on the remaining target mechanisms, while approximating the correlations among these remaining mechanisms. Related moment-matching conditions arise in the analysis of classical iterative decoding~\cite{1302292}.

This approximation can be relaxed by retaining the joint conditional distribution within a larger region $R$ containing $e$. Writing $\Phi(x)=\Phi(x_R\mid x_{-R})\,\Phi(x_{-R})$, where $x_R$ and $x_{-R}$ denote the restrictions of $x$ to the target mechanisms inside and outside $R$, respectively, and replacing $\Phi(x_{-R})$ by $\Psi(x_{-R})$ gives the self-consistency condition
\begin{equation}
  \bar\psi_e(b)\propto\mathbb E_{\bar\Psi}\Bigg[
  \frac{\Phi(b,x_{R\setminus\{e\}}\mid x_{-R})}
  {\bar\Psi(x_{R\setminus\{e\}})}
  \,\Bigg|\,x_e=b,\tilde{s}\Bigg].
  \label{eq:cm-region}
\end{equation}
Taking $R=\{e\}$ recovers the $\rho=1$ approximation, while taking $R$ to contain all target mechanisms recovers \autoref{eq:importance-form}. Evaluating the joint conditional evidence $\Phi(x_R\mid x_{-R})$ is however still in general intractable, so in practice this refinement would need to be combined with the truncation discussed below.

\paragraph{Truncating the conditional evidence.} The second approximation replaces $\Phi(b\mid x_{-e})$ by $\Phi(b\mid x_{N_e})$, neglecting conditional dependencies beyond the neighbourhood $N_e$. Although only the target mechanisms in $N_e$ share source mechanisms with $e$, conditioning on their configuration can induce dependencies between source mechanisms, allowing correlations to propagate beyond $N_e$. This approximation can be systematically refined by conditioning on successively larger neighbourhoods,
\begin{equation}
  \Phi(x_e\mid x_{-e})\approx\Phi(x_e\mid x_{N_e^{(r)}}),
\end{equation}
where $N_e^{(r)}$ consists of all target mechanisms $f\neq e$ within graph distance $r$ of $e$, with two target mechanisms adjacent if they share a source mechanism, so that $N_e^{(1)}=N_e$. As shown in \appref{sec:local-evidence}, for local noise models with bounded connectivity, the conditional evidence can be evaluated at a cost that is independent of system size for any finite $r$. The accuracy of this approximation depends on the extent to which conditioning induces dependencies beyond the neighbourhood of $e$. For local noise models at low error densities, we expect these dependencies to decay with distance in typical configurations, so that relatively small neighbourhoods may suffice.

\paragraph{Dropping the conditioning on $x_e$.}
The third approximation drops the conditioning on $x_e=b$ in the expectation over the target posterior. In the reweighting scheme of \autoref{sec:cm}, this approximation is exact whenever
\begin{equation}
  \bar\Psi(x_{N_e}\mid x_e=b,\tilde{s})=\bar\Psi(x_{N_e}\mid \tilde{s}).
\end{equation}
This is the case whenever $e$ and the mechanisms in $N_e$ belong to disjoint components of the target DEM. For example, this holds for the surface code under depolarising noise with perfect syndrome measurements, where each $Y$ error is mapped onto one edge in each of the two disjoint $X$ and $Z$ matching graphs. More generally, this approximation can be avoided by sampling the target model with $x_e$ fixed to $b$, which amounts to removing mechanism $e$ from the target DEM and modifying the syndrome accordingly. This requires solving a separate sampling problem for each target mechanism and each value of $b$, rather than using the same set of configurations to reweight all target mechanisms. These sampling problems are however independent and can be solved in parallel.

\section{Ensembling with shared reweighting}
\label{sec:ensemble}

For the surface code under circuit-level noise, ensembling has been shown to substantially improve the performance of correlated matching decoders~\cite{shutty2024efficientnearoptimaldecodingsurface}. In the resulting decoder, Harmony, each ensemble member performs two passes of matching with independently perturbed priors, using its own first-pass matching solution to reweight the second pass. The final matching solutions are then combined to obtain a single decoding decision, a procedure referred to as pooling.

Our generalised correlated decoding scheme allows information from the ensemble members to be combined at the reweighting stage itself. We first perform $N$ passes of MWPM, each with an independent perturbation of the static weights. Taking the resulting matching solutions $\hat{x}^{(1)},\dots,\hat{x}^{(N)}$ as heuristic samples, we compute a single set of reweighted probabilities,
\begin{equation}
    \psi_e(1) = \frac{1}{N}\sum_{n=1}^{N}
    \Phi\big(x_e=1\mid\hat{x}^{(n)}_{N_e}\big).
    \label{eq:ens-weights}
\end{equation}
We then construct a second ensemble of $N$ matching decoders by independently perturbing these reweighted probabilities. In contrast to Harmony, the reweighting of each member of the second ensemble thus includes information from all $N$ first-pass matching solutions.

The matching solutions from the second ensemble can be pooled using the three methods introduced in Ref.~\cite{shutty2024efficientnearoptimaldecodingsurface}, summarised in \autoref{tab:pooling}. For likelihood-based pooling, Harmony assigns each matching solution $\hat{x}$ a likelihood $\max_{z:Az=\hat{x}}P(z)$. We compare the performance of our ensembling scheme with that of Harmony in \autoref{sec:cm-numerics}.
\begin{table}[h]
    \centering
    \begin{tabular}{@{}lp{0.55\columnwidth}@{}}
        \toprule
        Pooling method & Decoding decision \\
        \midrule
        Vote & Most frequent logical outcome. \\[3pt]
        Most-likely-error & Logical outcome of the most likely configuration. \\[3pt]
        Sum-likelihood & Logical outcome with the largest summed likelihood over distinct configurations. \\
        \bottomrule
    \end{tabular}
    \caption{Pooling methods for combining the matching solutions of an ensemble into a single decoding decision.}
    \label{tab:pooling}
\end{table}

\section{Evaluating the local conditional probabilities}
\label{sec:local-evidence}

The reweighting scheme of \autoref{eq:cm-update} requires the evaluation of the local conditional probabilities $\Phi(x_e=b\mid x_{N_e})$ under the induced prior $\Phi(x)$. We first derive an exact expression for these probabilities and then introduce an approximation that further reduces the computational cost. Throughout this appendix, we use $P$ to denote probabilities under the joint distribution $P(z,x)=P(z)\ident[x=Az]$, whose marginal over the target variables is the induced prior $\Phi(x)=\sum_z P(z,x)$.

\subsection{Exact evaluation}

Let $E_e$ denote the set of source mechanisms that flip target mechanism $e$, and $F_e$ the set of remaining source mechanisms that flip at least one mechanism in its neighbourhood $N_e$,
\begin{align}
    E_e &= \{h:A_{eh}=1\},\\
    F_e &= \{h\notin E_e:A_{fh}=1
    \text{ for some }f\in N_e\}.
\end{align}
By construction, the remaining source mechanisms contribute to neither $x_e$ nor $x_{N_e}$ and can therefore be marginalised out. The relevant components of the map $x=Az$ are
\begin{align}
    x_e &= \bigoplus_{h\in E_e}z_h,\\
    x_{N_e} &= A_{N_e,E_e}z_{E_e}\oplus A_{N_e,F_e}z_{F_e},
\end{align}
where $A_{N_e,E_e}$ denotes the block of $A$ with rows in $N_e$ and columns in $E_e$, and similarly for $A_{N_e,F_e}$.

Since $x_e=\bigoplus_{h\in E_e}z_h$, the local conditional probability can be written as
\begin{equation}
    \Phi(x_e=b\mid x_{N_e})
    =\sum_{z_{E_e}:\,\bigoplus_{h\in E_e}z_h=b}
    P(z_{E_e}\mid x_{N_e}).
\end{equation}
Using Bayes' rule, we obtain
\begin{equation}
\begin{split}
    \Phi(x_e=b\mid x_{N_e})\propto{}&
    \sum_{z_{E_e}:\,\bigoplus_{h\in E_e}z_h=b}P(z_{E_e})\\
    &\times P(x_{N_e}\mid z_{E_e}),
\end{split}
    \label{eq:local-evidence}
\end{equation}
where $P(z_{E_e})=\prod_{h\in E_e}p_h^{z_h}(1-p_h)^{1-z_h}$ is the marginal prior over the source mechanisms in $E_e$, and the normalisation is determined by summing over $b\in\{0,1\}$.

Since the source mechanisms in $E_e$ and $F_e$ are independent under the source prior, we have
\begin{equation}
\begin{split}
    P(x_{N_e}\mid z_{E_e})
    ={}&\sum_{z_{F_e}}P(z_{F_e})\\
    &\times\ident\big[x_{N_e}
    =A_{N_e,E_e}z_{E_e}\oplus A_{N_e,F_e}z_{F_e}\big].
\end{split}
\end{equation}

The direct evaluation of \autoref{eq:local-evidence} thus involves a sum over $2^{|E_e|+|F_e|}$ source configurations. For local noise models and DEM maps with bounded connectivity, the computational cost per target mechanism is independent of system size, but can nevertheless be prohibitive in practice. For example, for the rotated surface code under uniform circuit-level depolarising noise, a target mechanism can have $|E_e|>40$ and $|F_e| > 200$. We therefore introduce an approximation to $\Phi(x_e=b\mid x_{N_e})$ that avoids this exponential cost in $|E_e|+|F_e|$.

\subsection{Approximate evaluation}
\label{sec:conditional_factorised}

Neglecting the correlations between source mechanisms induced by conditioning on $x_{N_e}$, we approximate
\begin{equation}
    P(z_{E_e}\mid x_{N_e})
    \approx\prod_{h\in E_e}P(z_h\mid x_{N_e}).
\end{equation}
Since $x_e$ is the parity of the source mechanisms in $E_e$, this gives
\begin{equation}
    \Phi(x_e=b\mid x_{N_e})\approx
    \frac{1}{2}\left(
    1+(-1)^b\prod_{h\in E_e}(1-2\pi_{he})
    \right),
    \label{eq:approx-local-evidence}
\end{equation}
where $\pi_{he}$ denotes our estimate of $P(z_h=1\mid x_{N_e})$.

The direct evaluation of $P(z_h=1\mid x_{N_e})$ still has a cost exponential in $|E_e|+|F_e|$. We therefore retain only the evidence from the target mechanisms flipped by $h$, $B_e(h)=\{f\neq e:A_{fh}=1\}$, and treat their configurations as conditionally independent given $z_h$. Using Bayes' rule, we obtain
\begin{equation}
    \pi_{he}=
    \frac{p_h\prod_{f\in B_e(h)}P(x_f\mid z_h=1)}
    {\displaystyle
    \sum_{a\in\{0,1\}}P(z_h=a)
    \prod_{f\in B_e(h)}P(x_f\mid z_h=a)}.
    \label{eq:source-conditional}
\end{equation}
The individual likelihoods are given exactly by
\begin{equation}
    P(x_f\mid z_h)=
    \begin{cases}
        q_{fh}, & x_f\oplus z_h=1,\\
        1-q_{fh}, & x_f\oplus z_h=0,
    \end{cases}
\end{equation}
where
\begin{equation}
    q_{fh}=\frac{1}{2}\Bigg(
    1-\prod_{\substack{h'\neq h\\A_{fh'}=1}}(1-2p_{h'})
    \Bigg)
\end{equation}
is the probability that an odd number of source mechanisms other than $h$ flip target mechanism $f$.

The probabilities $q_{fh}$ depend only on the source priors and the map $A$, and can be precomputed with a memory cost linear in the number of nonzero entries of $A$. Evaluating \autoref{eq:approx-local-evidence} then costs $O\big(|E_e|+\sum_{h\in E_e}|B_e(h)|\big)$, and can hence be performed efficiently in practice. We use this approximation for all results in \autoref{sec:cm-numerics}.
\end{document}